\documentclass[aps,prd,reprint,amsmath,amssymb,nofootinbib,floatfix]{revtex4-2}
\usepackage{bm,slashed,bbm,mathrsfs,booktabs,array,graphicx,hyperref}
\newcommand{\Eq}[1]{\eqref{#1}}
\newcommand{\eq}[2]{\begin{align}\label{#1}#2\end{align}}
\numberwithin{equation}{section}
\renewcommand{\thesection}{\arabic{section}}
\newcommand{\eqo}[1]{\begin{align*}#1\end{align*}}
\newcommand{\nn}{\nonumber}
\newcommand{\pa}{\partial}
\newcommand{\ep}{\epsilon}
\newcommand{\ka}{\kappa}

\newcommand{\Rea}{\operatorname{Re}}
\newcommand{\Ima}{\operatorname{Im}}
\newcommand{\FP}{\operatorname{FP}}
\newcommand{\Res}{\operatorname{Res}}

\newcommand{\dd}{\,d}
\allowdisplaybreaks[2]
\hypersetup{hidelinks}
\begin{document}
\title{Vacuum energy and charge of a spinor field in the background of a point charge}
\author{M. Bordag}
\email{bordag@theor.jinr.ru}
\affiliation{Bogoliubov Laboratory of Theoretical Physics, Joint Institute for Nuclear Research, 141980 Dubna, Russian Federation}
\affiliation{Institute for Theoretical Physics, University of Leipzig, IPF 231101, D-04081 Leipzig, Germany}
\author{I. G. Pirozhenko}
\email{pirozhen@theor.jinr.ru}
\affiliation{Bogoliubov Laboratory of Theoretical Physics, Joint Institute for Nuclear Research, 141980 Dubna, Russian Federation}
\date{29 December 2026}
\begin{abstract}
Does the Dirac vacuum give an isolated point charge a definite self-energy? We place a subcritical point charge at the center of a spherical MIT bag and calculate the change in the vacuum energy due to the charge. We use the spectral zeta and eta functions to treat the energy and the total vacuum charge within the same framework. A uniform expansion of the Kummer functions allows us to continue the spectral sums and determine the heat-kernel coefficients for the singular Coulomb potential. After subtraction of the heat-kernel terms through order two, the energy change approaches a finite, generally nonzero value as the cavity radius tends to infinity. This value depends on how one fixes the rest energy of the source. We require the renormalized vacuum energy to vanish as the Dirac mass tends to infinity. Since the mass also enters the heat-kernel coefficients, this condition requires additional finite subtractions. We calculate these terms, including the boundary contributions, and find that the resulting Coulomb-induced energy vanishes in infinite space. The normalized total vacuum charge vanishes already at finite radius as long as no level crosses zero. Both results are compatible with nonzero local vacuum polarization.
\end{abstract}
\maketitle

\section{\label{T1}Introduction}
The response of the Dirac vacuum to an external Coulomb field is a basic problem of quantum electrodynamics. Vacuum polarization in this background goes back to Uehling and to Wichmann and Kroll \cite{wich56-101-843}; strong-field phenomena are discussed in \cite{greiner85}. Much of this literature concerns a local induced charge or energy density. The corresponding total vacuum energy and total charge require a common spectral regularization, in particular when bound levels accumulate at the continuum threshold.

Can one assign a definite vacuum self-energy to an isolated point charge? Two questions arise here. First, does the total energy approach a finite limit as the outer boundary is removed? Second, if it does, can one change this limit by a finite redefinition of the rest energy of the source? To answer them we place the charge at the center of a finite spherical cavity of radius $R$ and remove the outer boundary only after regularization and renormalization. The discrete spectrum in the cavity makes the two spectral functions well defined in half-planes of absolute convergence. At fixed $R$ only finitely many levels lie in the mass gap. We can therefore include them in the same contour as the other levels of each energy sign. In infinite space the Coulomb bound states accumulate at a threshold, and the asymptotic scattering phase contains a term logarithmic in the distance. The finite cavity avoids both the separate summation of this series and the definition of a scattering phase at infinity.

The MIT bag condition makes the normal current vanish \cite{chod74-9-3471}; the free-bag energy and its geometrical counterterms were studied in \cite{milt80-22-1444,milt83-150-432,bord97-56-4896,eliz98-31-1743}.

In contrast to the earlier scalar calculation \cite{bord26-1}, the spinor problem contains the mass in the radial interaction and in the mixed boundary conditions of the squared Hamiltonian. This requires care with the finite large-mass normalization: subtracting the fixed-mass heat-kernel terms up to order two is not sufficient. In the point-charge problem the characteristic function is a combination of Kummer functions; we use the expansion with three large parameters developed by Temme and Veling \cite{temm22-33-1221} and retain selected factors unexpanded to control the radial endpoints.

An important connection between the energy and charge normalizations is their role in restoring static gauge invariance. A constant shift of the electrostatic potential leaves the electric field unchanged, but the analytic continuation of the signed spectrum can produce a finite change in the energy and a nonzero eta invariant, even without a level crossing. The two artifacts are related by differentiation of the spectral energy with respect to the shift. We test their subtraction independently using the exactly shifted free-bag spectrum in Sec.~\ref{T25}. In a smooth background, the remaining bulk field-strength counterterm implements the familiar zero-momentum charge-renormalization condition on the polarization tensor.

The general part below is formulated for a spherical static background, including a sufficiently smooth charge distribution. The worked example is the regular subcritical point charge. The point origin is singular, so the smooth local heat-kernel formulas cannot be applied there without further analysis. The extended-source calculations of \cite{gras22-106-013003,kras22-2209-00125} concern a different source realization and (in supercritical applications) a different vacuum occupation; the limit of shrinking a smooth source is not proved here. We study the static vacuum defined by the sign of the Hamiltonian on a branch without a zero crossing. We quantize the spinor field in a prescribed electrostatic background. Thus the construction of asymptotic charged states dressed by soft photons does not enter the calculation. A free photon field with fixed, charge-independent boundary conditions would contribute the same cavity energy at $\alpha$ and at zero coupling. This contribution cancels in the difference. Finite volume alone does not suppress the coupling to dynamical photons. Radiative corrections involving internal photon lines lie beyond the present approximation.

Section~\ref{T2} introduces the spectral functions and the normalization conditions. We determine the point-charge spectrum in Sec.~\ref{Tpoint} and continue the spectral sums in Secs.~\ref{T3}--\ref{T5}. Section~\ref{T7} deals with the total charge. In Sec.~\ref{T10} we complete the mass normalization and in Sec.~\ref{Tresults} we examine the dependence on the cavity radius. We use $\hbar=c=1$.

\section{\label{T2}Spectral representation and renormalization}
\subsection{The spectrum and the two spectral functions}
Let $M$ be the physical spinor mass (inverse length), $V=eA_0$ the potential energy with the sign included in the definition of $A_0$, and $B_R$ the ball. The electrostatic Dirac problem is
\eq{g:H}{
 H(V)=-i\bm\alpha_D\cdot\nabla+\beta_D M+V,
}
where $\bm\alpha_D$ and $\beta_D$ are the usual Dirac matrices.

We take a self-adjoint realization, with no eigenvalue at zero. For a smooth bounded potential, $V$ acts by bounded multiplication. The domain of $H(V)$ is therefore the domain of the free Dirac operator with the MIT condition on a spherical surface of radius $r = R$ (with outward unit normal $\hat{\mathbf{r}}$),
\eq{g:MIT}{
	(1+i\bm\gamma\cdot\widehat{\bm r})\psi\big|_{r=R}=0.
}
For the point charge the boundary condition  \Eq{g:MIT} leaves open the behavior at $r=0$, which we specify in Sec.~\ref{Tpoint}.

For a central potential the total angular momentum $j$ is conserved. We write $\nu=j+1/2=1,2,\ldots$. For each $j$ there are two channels of opposite parity, distinguished by the Dirac quantum number $\kappa=\sigma\nu$, $\sigma=\pm1$. In each channel we enumerate the positive and negative levels separately, using $n=1,2,\ldots$ for the radial index and $\epsilon=\pm1$ for the energy sign.

Following \cite{BKMM}, we denote the complete set of quantum numbers by $J=(n,\sigma,\epsilon,\nu,m_j)$. The eigenvalue $\lambda_J$ is independent of the magnetic quantum number $m_j$. Summing over $m_j=-j,\ldots,j$ therefore gives the factor $2j+1=2\nu$. For any function $f$ of the eigenvalue we have
\[
 \sum_J f(\lambda_J)=
 \sum_{\nu=1}^\infty 2\nu\!
 \sum_{\sigma,\epsilon=\pm1}\sum_{n=1}^\infty
 f(\lambda_{n\sigma\epsilon\nu}).
\]
With symmetric ordering the formal vacuum energy and charge are
\eq{g:formal}{
 E_0&=-\tfrac12\sum_{J}|\lambda_{J}|, &
 Q_{\rm vac}&=\tfrac e2\sum_{J}\operatorname{sgn}\lambda_{J},\\\nn
 \widehat Q&=-\tfrac e2\int_{B_R}\dd^3x\,[\widehat\psi^\dagger,\widehat\psi].
}

{A pair of levels with energies $+E$ and $-E$ contributes $-E$ to the vacuum energy and zero to the charge. In an electrostatic field the two spectra need no longer be symmetric. To regularize the sums in \Eq{g:formal} we introduce}
\eq{g:spec}{
 \zeta(s)&=\operatorname{Tr}|H|^{-2s}= \sum_{J} |\lambda_{J}|^{-2s},\\\nn
 \eta(s)&=\operatorname{Tr}\big[H|H|^{-s-1}\big]= \sum_{J} (\operatorname{sgn} \lambda_{J})\, |\lambda_{J}|^{-s}.
}
The absolute-convergence half-planes are $\Re s>3/2$ and $\Re s>3$, respectively. With an arbitrary mass $\mu$,
\eq{g:obs}{
 E_0(s)&=-\frac{\mu^{2s+1}}2\zeta(s), & s&\to-\tfrac12,\\\nn
 Q_{\rm vac}(s)&=\frac e2\mu^s\eta(s), &s&\to0.
}
Charge conjugation gives $\zeta(s;-V)=\zeta(s;V)$ and $\eta(s;-V)=-\eta(s;V)$, in particular $\eta(s;0)=0$. The empty bag is not subtracted at this stage.

\subsection{Characteristic functions and contours}

To find the eigenvalues we first separate the angular variables. Suppressing $m_j$, we write the spinor as
\eq{g:ansatz}{
 \psi(\bm r)=\frac1r\begin{pmatrix}
 G(r)\Omega_\kappa(\hat{\bm r})\\ iF(r)\Omega_{-\kappa}(\hat{\bm r})
 \end{pmatrix}.
}
The factor $1/r$ cancels the radial Jacobian in the norm, leaving $\int_0^R (|G|^2+|F|^2)\dd r$. The phase $i$ allows us to choose real radial functions for real energies. The two spherical spinors have opposite parity. With our phase convention they obey
\eq{g:parity}{
 (\bm\sigma\cdot\hat{\bm r})\Omega_{\pm\kappa}=-\Omega_{\mp\kappa},
}
where $\bm\sigma$ denotes the Pauli matrices. We use $E$ for the signed spectral parameter in $H\psi=E\psi$. The radial equations are then
\eq{g:radial}{
	G'+\frac{\ka}{r}G&=(M+E-V)F,\\\nn
	F'-\frac{\ka}{r}F&=(M-E+V)G,
}
where the primes denote derivatives with respect to $r$. Differentiating each equation and using \Eq{g:radial} again to replace $G'$ and $F'$ gives a second-order system for $u=(G,F)^T$. Writing $p^2=E^2-M^2$, we obtain $\mathcal L_\kappa(E)u=p^2u$ with
 \eq{g:pencil}{
 	\mathcal L_\ka(E)&=-\mathbb I_2\frac{d^2}{dr^2}
 	+\frac1{r^2}\begin{pmatrix}\ka(\ka+1)&0\\0&\ka(\ka-1)\end{pmatrix}\\\nn
 	&\quad+(2EV-V^2)\mathbb I_2
 	+V'\begin{pmatrix}0&-1\\1&0\end{pmatrix}.
 }
The term $2EV$ on the left and $E^2$ on the right make this a quadratic eigenvalue problem (an operator pencil \cite{markus1988pencil}). A solution of the second-order system must still satisfy \Eq{g:radial}. We therefore construct the modes from the first-order equations. For the heat trace we use the square of the original Hamiltonian $H$.

It remains to impose the boundary condition. In the Dirac representation the off-diagonal blocks of $\bm\gamma$ are $\bm\sigma$ and $-\bm\sigma$. Thus the upper two components of \Eq{g:MIT}, multiplied by $R$, give
\begin{align*}
 0&=G(R)\Omega_\kappa
 -F(R)(\bm\sigma\cdot\hat{\bm r})\Omega_{-\kappa}\\
 &=[G(R)+F(R)]\Omega_\kappa,
\end{align*}
where we used \Eq{g:parity}. The lower components give the same condition. It ensures that the radial probability current $\psi^\dagger(\bm\alpha_D\cdot\hat{\bm r})\psi$ vanishes at the wall.

For a trial energy $E$ we take the solution regular at the origin and evaluate the boundary condition at $R$. This defines the characteristic function
\eq{eq:mit_bag_radial}{
 \Phi_{\sigma,\nu}(E)=G(R;E)+F(R;E).
}
Its zeros are precisely the allowed energies in that channel. The product $\Phi_\nu(E)=\Phi_{+1,\nu}(E)\Phi_{-1,\nu}(E)$ includes both parities.

For a smooth potential the regular solution is normalized by an energy-independent leading coefficient at the origin. Artificial poles and zeros from other normalizations must be removed.

Near a simple zero $E=\lambda_J$, the logarithmic derivative $\pa_E\ln\Phi_\nu$ has a pole with residue one. Hence a contour integral of this derivative, multiplied by a weight, sums that weight over the enclosed levels, with multiplicities. We choose $\mathcal C_\epsilon$ to enclose the levels of sign $\epsilon$, so that $\epsilon E$ is positive on the corresponding real half-axis. The argument principle gives
\eq{g:contour}{
 \zeta(s)&=\sum_{\nu=1}^\infty 2\nu\sum_{\ep=\pm1}
 \int_{\mathcal C_\ep}\frac{\dd E}{2\pi i}
 (\ep E)^{-2s}\pa_E\ln\Phi_\nu(E),\\\nn
 \eta(s)&=\sum_{\nu=1}^\infty 2\nu\sum_{\ep=\pm1}\ep
 \int_{\mathcal C_\ep}\frac{\dd E}{2\pi i}
 (\ep E)^{-s}\pa_E\ln\Phi_\nu(E).
}
The energy-plane contours include gap levels. To see the origin of the different trigonometric factors, reflect the negative real axis onto the positive one by writing $E=\ep\lambda$. In the right half-plane the upper imaginary ray is traversed towards zero and the lower one away from zero. For a weight $\lambda^{-q}$ the two rays therefore enter with coefficients $-e^{-i\pi q/2}$ and $e^{i\pi q/2}$, respectively, apart from the common factor $1/(2\pi i)$. Under the reflection the two logarithms are interchanged. Adding the signs at $q=2s$ gives $2i\sin(\pi s)$ multiplying their sum. Taking their difference at $q=s$ gives $-2\cos(\pi s/2)$ multiplying the logarithmic difference. This also fixes the sign in the charge formula.

Rotating to the imaginary energy axis, write $p=i\xi$, $\xi\ge M$, and $L_{\pm,\nu}(\xi)=\ln\Phi_\nu(\pm i\sqrt{\xi^2-M^2})$. The branches are continued from the original contours (not reduced modulo $2\pi$). Then
\eq{g:rot}{
 \zeta(s)&=\frac{\sin\pi s}{\pi}\sum_\nu2\nu\int_M^\infty\dd\xi\,
 (\xi^2-M^2)^{-s}\\\nn
 &\qquad\times\pa_\xi(L_{+,\nu}+L_{-,\nu}),\\\nn
 \eta(s)&=-\frac{\cos(\pi s/2)}{\pi}\sum_\nu2\nu
 \int_M^\infty\dd\xi\,(\xi^2-M^2)^{-s/2}\\\nn
 &\qquad\times\pa_\xi[(L_{+,\nu}-L_{-,\nu})/i].
}
For characteristic functions real on the real axis the two logarithms are complex conjugates. Thus the energy probes the logarithm of the modulus and the charge probes the phase. We can initially cut off the angular sum or introduce an auxiliary regulator. We perform the contour deformation and the large-energy subtractions before removing this regulator. In general there is no common convergence strip for the original double sum and every uncut rotated radial integral. The energy-plane construction retains levels in the mass gap without a separate bound-state prescription.

\subsection{Heat traces and divergent parts}
The contour integrals are convenient for computing the spectrum. To identify the ultraviolet terms we instead weight each level by $e^{-t\lambda_J^2}$. As $t$ decreases, levels of increasingly high energy contribute. We factor out $e^{-tM^2}$ and use the projectors $\Pi_\epsilon$ onto the positive and negative spectra to define the reduced heat traces
\eq{g:heat}{
 K_\ep(t;M)&=\operatorname{Tr}\big[\Pi_\ep e^{-t(H^2-M^2)}\big],\\\nn
 K_\ep(t;M)&\sim\frac1{(4\pi t)^{3/2}}
 \sum_{n\in\frac12\mathbb N_0}a_n^{(\ep)}(M)t^n,\\\nn
 K_E&=K_++K_-,\quad
 K_Q=K_+-K_-,\\\nn
 a_n^E&=a_n^{(+)}+a_n^{(-)},\quad
 a_n^Q=a_n^{(+)}-a_n^{(-)}.
}
Here $n=0,1/2,1,\ldots$. For a smooth potential the half-integer orders in $K_E$ come from the boundary. The difference $K_Q$ can also have bulk contributions at these orders, as the term proportional to $\int_{B_R} V\dd^3x$ in \Eq{g:hkQ} will illustrate. The ordinary small-$t$ expansion is at fixed $M$, not a large-$M$ expansion. The Mellin representations are
\eq{g:mellin}{
 \Gamma(s)\zeta(s)&=\int_0^\infty\dd t\,t^{s-1}e^{-tM^2} K_E(t;M),\\\nn
 \Gamma(s/2)\eta(s)&=\int_0^\infty\dd t\,t^{s/2-1}e^{-tM^2} K_Q(t;M).
}
We define the subtractions at $s=-1/2$ and $s=0$, respectively, by inserting the heat-kernel expansion \Eq{g:heat} into \Eq{g:mellin}. Displaying the power terms through $n=4$, we obtain
\eq{g:div}{
 \zeta^{\rm div}(s)&=\sum_{n\le4}'\frac{a_n^E(M)}{(4\pi)^{3/2}}
 \frac{\Gamma(s+n-3/2)}{\Gamma(s)}M^{3-2s-2n}+\cdots,\\\nn
 \eta^{\rm div}(s)&=\sum_{n\le4}'\frac{a_n^Q(M)}{(4\pi)^{3/2}}
 \frac{\Gamma(s/2+n-3/2)}{\Gamma(s/2)}M^{3-s-2n}+\cdots.
}
We have included more heat-kernel coefficients in \Eq{g:div} than are required to remove the ultraviolet divergences ($n\le2$). The coefficients themselves contain powers of $M$ which can compensate the inverse powers of $M$ in \Eq{g:div}. Consequently, some ultraviolet-finite terms in the vacuum energy survive as $M\to\infty$ and must be subtracted to satisfy the normalization condition \Eq{g:norm}. For the surface contributions this may require summing an infinite series of heat-kernel coefficients, as discussed in Sec.~\ref{T25} and, for the empty bag, in Appendix~\ref{App:mass}.

The primes in \Eq{g:div} indicate that we retain the full terms through $n=2$ for the energy and $n=3/2$ for the charge. At higher orders we retain only those parts that do not vanish as $M\to\infty$ at fixed $V$ and $R$, including constants. For $\eta$ the factor $1/\Gamma(s/2)$ makes every ordinary power term with $n>3/2$ vanish at $s=0$. The dots allow for further contributions to the subtraction. The additional logarithmic term in the charge heat trace for the point-Coulomb potential is treated in Sec.~\ref{T7}.

\subsection{Normalization condition and computational splitting}
We impose the condition introduced for massive fields in \cite{bord97-56-4896,eliz98-31-1743} on the complete physical mass, keeping $V$ and the geometry fixed:
\eq{g:norm}{
 \lim_{M\to\infty} E_0^{\rm ren}(M,V,R)&=0,\\\nn
 \lim_{M\to\infty} Q_{\rm vac}^{\rm ren}(M,V,R)&=0.
}
The motivation is that a virtual particle of mass $M$ propagates over a typical Euclidean distance of order $1/M$. This distance shrinks even though individual cavity eigenfunctions can extend over the whole ball. To see what the condition requires, consider the energy counterterm from a single order $n>2$,
\eq{g:higher}{
 -\frac{\Gamma(n-2)}{32\pi^2}a_n^E(M)M^{4-2n}.
}
For example, terms proportional to $M^2$ in $a_3^E$ and to $M^4$ in $a_4^E$ compensate the factors $M^{-2}$ and $M^{-4}$ in \Eq{g:higher}. They leave finite constants as $M\to\infty$. Omitting them would violate \Eq{g:norm}. For a smooth potential all bulk terms with $n>4$ decrease as $M$ increases.

At the boundary the Robin coefficient is linear in $M$. A surface term proportional to $M^{2n-1}$ in $a_n^E$ would contribute as $M^3$ in \Eq{g:higher}, independently of $n$. Only terms that survive the large-mass limit enter the additional subtraction.

Let $F=\zeta$ or $\eta$, with $s_*=-1/2$ or $0$, respectively. With the common scale factors of \Eq{g:obs} understood, we subtract $F^{\rm div}$ as defined in \Eq{g:div}. This defines the renormalization. To perform the analytic continuation in $s$, we subtract enough terms of the asymptotic expansion of the integrand in \Eq{g:rot} to make the remaining integral and sum converge at $s_*$. We denote the contribution of these terms by $F^{\rm as}(s)$ and add it back after analytic continuation. This gives
\eq{g:split}{
 F^{\rm ren}&=\lim_{s\to s_*}[F(s)-F^{\rm div}(s)],\\\nn
 F^{\rm num}&=\lim_{s\to s_*}[F(s)-F^{\rm as}(s)],\\\nn
 F^{\rm an}&=\lim_{s\to s_*}[F^{\rm as}(s)-F^{\rm div}(s)],\\\nn
 F^{\rm ren}&=F^{\rm num}+F^{\rm an}.
}
For example, including one more convergent term in $F^{\rm as}$ may speed up the numerical summation. Its contribution then moves from $F^{\rm num}$ to $F^{\rm an}$ and cancels in their sum. It is this sum to which we apply \Eq{g:norm} before taking $R\to\infty$.

\subsection{Coefficients for smooth electrostatic fields}
For a smooth spherically symmetric potential put
\eq{g:integrals}{
 I_j=\int_{B_R}\dd^3x\, V^j,&\qquad
 {I_{\nabla}}=\int_{B_R}\dd^3x\,(\nabla V)^2,\\\nn
 \Sigma_j=\int_{\partial B_R}\dd S\,V^j,&\qquad K=2/R.
}

Here $I_j$ and $\Sigma_j$ are the volume and surface integrals of the $j$th power of $V$. The integral $I_{\nabla}$ measures the electric field energy up to a constant factor, and $K$ is the trace of the outward extrinsic curvature.

When passing from the first-order Dirac operator to the second-order  Laplace-type operator
	\eq{g:Ltype}{ H^2 - M^2 = -(\mathcal{D}_i\mathcal{D}_i + \mathcal{E}), \\\nn
	\mathcal D_i=\pa_i+iV\alpha_{D,i}, \quad \mathcal E=2V^2-2M\beta_D V, 
}	
the MIT bag condition for the squared operator gives a Dirichlet condition on one subspace and a Robin condition $P_{\mathrm{Robin}}(\mathcal D_n+S)\psi|_{r=R}=0$ on the orthogonal subspace. The complementary rank-two projectors are $P_{\mathrm{Robin}}=\tfrac12(1-i\bm{\gamma}\cdot\hat{\mathbf r})$ and $1-P_{\mathrm{Robin}}$, with $S=-(M+K/2)P_{\mathrm{Robin}}$. Here $\hat{\mathbf r}$ is the outward unit normal, whereas $\mathcal D_n=-\hat r_i\mathcal D_i$ is the inward covariant normal derivative. Then the standard mixed-boundary heat-kernel formulas of \cite{bran90-15-245,bran99-563-603,vass03-388-279,kali17-77-880}  give for $a^E$ defined in \Eq{g:heat}
%
\eq{g:hkE}{
 a_0^E={}&16\pi R^3/3,\qquad a_{1/2}^E=0,\\\nn
 a_1^E={}&-16\pi(MR^2+R/3)+8I_2,\\\nn
 a_{3/2}^E={}&(4\pi)^{3/2}(M^2R^2+MR),\\\nn
 a_2^E={}&16\pi\left(-\tfrac23 M^3R^2-\tfrac23M^2R
 +\tfrac{M}{15}+\tfrac1{63R}\right)\\\nn
 &+8M^2 I_2-\tfrac43 {I_{\nabla}}.
}
The full heat coefficient of order $t^2$ contains only the field-strength term $-4{I_{\nabla}}/3$ after the $M^2I_2$ terms cancel against the exponential factor in \Eq{g:mellin}.

For the charge \Eq{g:formal}, set $H_\tau=H(\tau V)$, $0\le\tau\le1$, with normalized eigenstates $H_{\tau}\psi_{J}(\tau) = \lambda_{J}(\tau)\psi_{J}(\tau)$ and assume no zero crossings ($\lambda_{J}(\tau) \neq 0$). Then the signs $\operatorname{sgn}\lambda_{J}$ are independent of $\tau$. Differentiating $\eta(s; H_{\tau}) = \sum_{J} (\operatorname{sgn}\lambda_{J})[\lambda_{J}(\tau)^2]^{-s/2}$ in its convergence region ($\operatorname{Re} s > 3$) and applying the Hellmann--Feynman theorem $\partial_{\tau}\lambda_{J} = \langle\psi_{J}|V|\psi_{J}\rangle$ gives the eta variation formula \cite{kirc06-39-9573}
\eq{g:etav}{
 \pa_\tau\eta(s;H_\tau)=-s\operatorname{Tr}
 [V(H_\tau^2)^{-(s+1)/2}].
}

We express the right-hand side of the variation formula~\Eq{g:etav} as a Mellin transform of the weighted (smeared) heat trace $\operatorname{Tr}\bigl[V e^{-tH_{\tau}^2}\bigr]$:
\eqo{
 \pa_\tau\eta(s;H_\tau)&=-\frac{s}{\Gamma((s+1)/2)}\int_0^\infty\dd t\,t^{(s+1)/2-1}\\
 &\quad\times\operatorname{Tr}\bigl[V e^{-tH_\tau^2}\bigr].
}
For small $t \to +0$, the smeared trace admits the asymptotic expansion with the smearing function $V$:
\begin{equation*}
\operatorname{Tr}\bigl[V e^{-tH_{\tau}^2}\bigr] \sim \frac{1}{(4\pi t)^{3/2}} \sum_{n \in \frac{1}{2}\mathbb{N}_0} b_n(\tau) \, t^n.
\end{equation*}

For $H_\tau$, we replace $V$ by $\tau V$ in both $\mathcal D_i$ and $\mathcal E$ in \Eq{g:Ltype}, so that $\mathcal E_\tau=2\tau^2V^2-2M\beta_D(\tau V)$, while the smearing function remains $V$. The standard spectral-geometry formulas for the smeared heat trace yield:
\eq{g:b}{
 b_0&=4I_1,\qquad b_{1/2}=0,\\\nn
 b_1(\tau)&=8\tau^2 I_3-4M^2 I_1-4(M+K/6)\Sigma_1.
}
The trace of the difference of the two boundary projectors is zero, so the normal derivative of the smearing function does not contribute. The pole of the weighted zeta function at $(s+1)/2=1/2$ implies $\pa_\tau\eta(0;H_\tau)=-b_1(\tau)/(4\pi^2)$. Integration from the empty bag gives
\eq{g:hkQ}{
 a_0^Q=a_1^Q&=0,\qquad a_{1/2}^Q=-\frac{16}{\sqrt\pi}I_1,\\\nn
 a_{3/2}^Q&=\frac8{\sqrt\pi}\left[-M^2I_1-\frac23 I_3
 +(M+K/6)\Sigma_1\right],\\\nn
 \eta(0)&=\frac1{\pi^2}\left[M^2I_1-\frac23 I_3
 +(M+K/6)\Sigma_1\right].
}
For smooth potentials $\eta(0)=\eta^{\rm div}(0)$ by \Eq{g:div}. After subtraction the Mellin integral is finite at zero, while $1/\Gamma(s/2)$ vanishes. Thus $\eta^{\rm ren}(0)=0$. This general renormalization argument confirms the known result that the total vacuum charge vanishes, also for finite \(R\). The singular point charge is considered separately in Sec.~\ref{T7}. In what follows, we focus on the vacuum energy.

\subsection{\label{T25}Counterterms and gauge invariance}
By \Eq{g:split}, the counterterm added to the energy is
\eq{2.5.1}{
 E_{\rm ct}(s)=\frac{\mu^{2s+1}}2\zeta^{\rm div}(s).
}
We denote by $\Delta E$ the finite part of this counterterm arising from orders $n>2$, including the summed surface terms. Terms independent of $V$ have the geometrical form $R^3,R^2,R,1,R^{-1}$ and are absorbed into the classical bag parameters \cite{eliz98-31-1743}. For the sphere these are the integrals of the volume, area and suitable curvature polynomials. The finite addition $\Delta E_{\rm bag}$ resums the higher mass-dependent surface terms; its explicit value is given in \Eq{mass:bagct} below.

For the bulk field-dependent terms, the necessary additional orders are
\eq{g:bulk34}{
 a_{3,C}^E\big|_{\rm bulk}&=-\tfrac43 M^2{I_{\nabla}}+O(M^0),\\\nn
 a_{4,C}^E\big|_{\rm bulk}&=\tfrac83 M^4I_4+O(M^2).
}
See also \cite[Eq.~(90)]{kali17-77-880}. In the mass-reduced bulk operator each insertion of $\mathcal E$ contains at most one power of $M$; $a_n$ has at most $M^n$, so orders $n>4$ decrease in \Eq{g:higher}. The additional terms in the bulk energy counterterm are therefore ${I_{\nabla}}/(24\pi^2)-I_4/(12\pi^2)$. The Robin endomorphism, however, has a power of $M$ per inverse boundary length and this counting does not truncate the boundary tower.

{A constant shift $V\mapsto V+c$ leaves the electric field unchanged. This gives a way to determine the missing surface terms. As long as no level crosses zero, $\lambda_J$ changes to $\lambda_J+c$ and $\pa_c|\lambda_J+c|=\operatorname{sgn}(\lambda_J+c)$. Differentiating \Eq{g:spec} in its domain of convergence and then continuing in $s$, we find}
\eq{g:shift}{
 \pa_c\zeta(s;V+c)&=-2s\,\eta(2s+1;V+c),\\\nn
 \pa_c E_0(s;V+c)&=s\mu^{2s+1}\eta(2s+1;V+c).
}
At $s=-1/2$ the latter tends to $-\eta(0;V+c)/2$ for a smooth background. Thus the finite part of the spectral energy has the following gauge-dependent local artefact:
\eq{g:artifact}{
 E_{\rm art}[V]={}&-\frac{M^2 I_2}{4\pi^2}+\frac{I_4}{12\pi^2}
 -\frac{M+K/6}{4\pi^2}\Sigma_2.
}
In fact \Eq{g:hkQ} gives $\pa_c E_{\rm art}=-\eta(0;V+c)/2$. Consequently the subtracted static energy is independent of an additive constant. This is also the required resummation of the field-dependent surface terms: evenness in $V$ and the dimensions of the nondecreasing local surface densities allow $M V^2$, $K V^2$ and $V\pa_n V$; the last term is excluded by the shift identity. This argument assumes a local massive expansion for the stated smooth static bag (a boundary $F^2$ term has too high a dimension). The coefficients can be tested independently as follows.

\paragraph{Constant electrostatic potential.}
For a constant potential the test is particularly simple. Label the positive free levels by $J$ and pair each one with its negative partner. The shifted energies are $\lambda_J^\pm=\pm E_J+c$, where $E_J>0$. Take $|c|<\min_J E_J$ so that no eigenvalue changes sign. The free-bag zeta function is $\zeta_0(w)=2\sum_J E_J^{-2w}$, with the magnetic degeneracies included. Expanding the shifted eigenvalues in the half-planes of convergence and continuing in $s$ gives
\eq{g:constspec}{
 \zeta(s;c)-\zeta_0(s)&=\sum_{k\ge1}
 \frac{(2s)_{2k}}{(2k)!}c^{2k}\zeta_0(s+k),\\\nn
 \eta(s;c)&=-\sum_{k\ge0}\frac{(s)_{2k+1}}{(2k+1)!}
 c^{2k+1}\zeta_0((s+2k+1)/2).
}
Here $(a)_k$ is the Pochhammer symbol. Only the free-bag heat trace is needed. With $\mathcal V=4\pi R^3/3$, $\mathcal S=4\pi R^2$, its coefficients for $H(0)^2$ are $b_0^{(0)}=4\mathcal V$, $b_{1/2}^{(0)}=0$ and $b_1^{(0)}=-4M^2\mathcal V-4(M+K/6)\mathcal S$. The corresponding free-zeta residues are
\eq{g:constres}{
 r_{3/2}&\equiv\Res_{w=3/2}\zeta_0(w)=\frac{\mathcal V}{\pi^2},\\\nn
 r_{1/2}&\equiv\Res_{w=1/2}\zeta_0(w)
 =-\frac{M^2\mathcal V+(M+K/6)\mathcal S}{2\pi^2}.
}
For $s=-1/2+\rho$, the first two binomial coefficients in the energy series are $-\rho+O(\rho^2)$ and $-\rho/6+O(\rho^2)$. All higher terms vanish at $\rho=0$: the free-zeta arguments are then above $3/2$. Similarly in the eta series at $s=0$, only the first two terms survive, with free-zeta arguments $1/2+s/2$ and $3/2+s/2$. Consequently
%
\eq{g:constfinal}{
	\FP[E_0(c)-E_0(0)]
	&=\frac{c^2}{2}r_{1/2}+\frac{c^4}{12}r_{3/2}\\\nn
	&=-\frac{c^2}{4\pi^2}
	[M^2\mathcal V+(M+K/6)\mathcal S]\\\nn
	&\quad+\frac{c^4\mathcal V}{12\pi^2},\\\nn
	\eta(0;c)&=-2c r_{1/2}-\frac23 c^3 r_{3/2}\\\nn
	&=\frac{c}{\pi^2}[M^2\mathcal V+(M+K/6)\mathcal S]-\frac{2c^3\mathcal V}{3\pi^2}.
}
These results were obtained without using the heat-kernel coefficients of the interacting operator. They agree exactly with \Eq{g:artifact} and \Eq{g:hkQ} for $I_j=c^j\mathcal V$, $\Sigma_j=c^j\mathcal S$, and ${I_{\nabla}}=0$. In particular, there is no pole in the energy difference, and $-\eta(0;c)/2$ is its derivative with respect to $c$. The residual terms are all nondecreasing in the physical mass $M$. Subtracting them according to \Eq{g:norm} thus yields $E_0^{\rm ren}(c)-E_0^{\rm ren}(0)=0$ and $Q_{\rm vac}^{\rm ren}(c)=0$. This directly verifies the static gauge restoration, including the boundary coefficient. The same spectrum independently checks the mass-reduced heat trace. Writing $K_0(t)=\operatorname{Tr}\exp[-t(H(0)^2-M^2)]$, we have the exact identity
\eq{g:constheat}{
 K_E(t;c)&=e^{-tc^2}\sum_{k\ge0}\frac{(2tc)^{2k}}{(2k)!}
 (M^2-\pa_t)^k K_0(t).
}
For the bulk part insert $K_0(t)=4\mathcal V/(4\pi t)^{3/2}$ in this identity and expand at fixed $M$:
\eq{g:constbulk}{
 K_E(t;c)\big|_{\rm bulk}
 &=\frac{4\mathcal V}{(4\pi t)^{3/2}}
 \left[1+2c^2t+2M^2c^2t^2\right.\\\nn
 &\qquad\left.+\frac23 M^4c^4t^4+O(t^5)\right].
}
In particular the bulk $a_{3,C}^E$ vanishes for a constant potential, and $a_{4,C}^E=8M^4 I_4/3$, as in \Eq{g:bulk34}. Expanding \Eq{g:constheat} with the free surface coefficients also gives no $c$-dependent contributions to $a_{3/2}^E$ or to the surface part of $a_2^E$, in agreement with \Eq{g:hkE}. The poles of the eta series in \Eq{g:constspec} at $s=3,2,1$ are respectively absent, $-4c r_{3/2}/(s-2)$, and absent. Using \Eq{g:mellin}, these give $a_0^Q=a_1^Q=0$ and $a_{1/2}^Q=-16c\mathcal V/\sqrt\pi$. The value $\eta(0;c)$ in \Eq{g:constfinal} then determines $a_{3/2}^Q$ through $\eta(0;c)=(a_{3/2}^Q-M^2a_{1/2}^Q)/(4\pi)^{3/2}$, again reproducing \Eq{g:hkQ}. The constant-potential test cannot check any terms proportional to the field strength, since ${I_{\nabla}}=0$.

With $\rho=s+1/2$, the complete smooth-source counterterm reads
\eq{g:ct}{
 E_{{\rm ct},C}={}&\frac{M^2 I_2}{4\pi^2}-\frac{I_4}{12\pi^2}
 +\frac{M+K/6}{4\pi^2}\Sigma_2\\\nn
 &+\frac{{I_{\nabla}}}{24\pi^2}\left[\frac1\rho-2\ln\frac{M}{2\mu}-1\right]
 +O(\rho),\\\nn
 \Delta E_C={}&-\frac{I_4}{12\pi^2}+\frac{{I_{\nabla}}}{24\pi^2}
 +\frac{M+K/6}{4\pi^2}\Sigma_2.
}
The last line is relative to the orders $n\le2$ in \Eq{g:div}. The field-strength term ${I_{\nabla}}=e^2\int \bm E^2\dd^3x$ is the Maxwell counterterm. Since $E_{\rm cl}={I_{\nabla}}/(2e^2)$, its coefficient is a renormalization of the classical electromagnetic energy. The other field-dependent terms are not individually gauge invariant: they remove the artifact \Eq{g:artifact} of the noncovariant spectral regulator and do not introduce new physical $A_0^2$ or $A_0^4$ interactions.

An independent weak-field test in infinite space fixes the finite part of the Maxwell counterterm. Set $f(x)=|x|^{1-2\rho}$, $E_k=\sqrt{k^2+M^2}$. The coefficient of $|V(\bm q)|^2$ in the raw spectral energy is the integral with measure $\dd^3k/(2\pi)^3$ of
\eq{g:weak}{
 -\frac{\mu^{2\rho}}4\sum_{\sigma,\tau=\pm1}
 &\left[1+\sigma\tau
 \frac{\bm k\cdot(\bm k+\bm q)+M^2}{E_kE_{k+q}}\right]\\\nn
 &\times\frac{f'(\sigma E_k)-f'(\tau E_{k+q})}
 {\sigma E_k-\tau E_{k+q}}.
}
The spin trace in brackets is that of the two free energy projectors. Expanding to $q^2$ and averaging over angles gives $-\mu^{2\rho}(1+\rho+O(\rho^2))I_\rho/6$, where $I_\rho=M^{-2\rho}\Gamma(\rho)/[(4\pi)^{3/2}\Gamma(3/2+\rho)]$ and $\int k^2 E_k^{-5-2\rho}\dd^3k/(2\pi)^3=3I_\rho/(3+2\rho)$. Thus the coefficient of ${I_{\nabla}}$ in the raw energy is
\eq{g:weakres}{
 -\frac1{24\pi^2\rho}
 +\frac1{12\pi^2}\left(\ln\frac{M}{2\mu}+\frac12\right).
}
It cancels precisely against \Eq{g:ct}. This agrees with the Uehling charge-renormalization condition $\Pi_{\rm ren}(0)=0$, not with an assertion that every source or boundary self-energy is fixed by that condition. Time-independent spatial gauge transformations are unitary and preserve the bag projector; together with \Eq{g:shift} this is the relevant static test. Full time-dependent Ward identities would require a covariant four-dimensional regulator or an equivalent proof. The singular point source is treated separately below; in particular taking its limit in nonintegrable smooth expressions is not justified.

\section{\label{Tpoint}The point-Coulomb spectrum}
We now specialize to $V(r)=-\alpha/r$ with $|\alpha|<1$. The condition at the wall alone cannot tell us which solution to use at the singular origin. We first ask whether square integrability suffices to select one. In \Eq{g:radial} we substitute $(G,F)^T\sim r^b (g,f)^T$ and retain the terms of order $r^{b-1}$. This gives
\[
 \begin{pmatrix}b+\ka&-\alpha\\ \alpha&b-\ka\end{pmatrix}
 \binom{g}{f}=0.
\]
The determinant vanishes for $b=\pm\gamma$, where $\gamma=\sqrt{\nu^2-\alpha^2}$. The factor $1/r$ in the spinor then gives the two behaviors $r^{\gamma-1}$ and $r^{-\gamma-1}$. Near the origin the norm and the expectation of $|V|$ involve the integrals
\begin{align*}
 \int_{r<\delta}|\psi|^2\dd^3x
 &\propto\int_0^\delta r^{\pm 2\gamma}\dd r,\\
 \int_{r<\delta}|V|\,|\psi|^2\dd^3x
 &\propto|\alpha|\int_0^\delta r^{\pm 2\gamma-1}\dd r.
\end{align*}
Both solutions are square-integrable only for $\gamma<1/2$, i.e., $\nu=1$ and $\sqrt{3}/2<|\alpha|<1$. At $\gamma=1/2$ the lower sign gives a logarithmically divergent norm. Requiring a finite expectation of $|V|$ excludes the lower sign even when both norms are finite. This selects the distinguished self-adjoint extension \cite{gallone2017dirac}. We call the less singular solution regular, although for $\nu=1$ and $\alpha\ne0$ even this spinor diverges as $r\to0$.

We assume no zero mode or change of the vacuum sector. In the rest of the spectral calculation the variables refer to the unit-radius ball:
\eq{2.2}{
 r/R&\mapsto r,\qquad m=MR,\quad p=Rp_{\rm phys},\\\nn
 &
 E=RE_{\rm phys},\quad \xi=R\xi_{\rm phys}.
}
We choose $\mu R=1$ in \Eq{g:obs}. The dependence on the arbitrary mass cancels in the energy and charge differences after renormalization. In terms of the dimensionless spectral functions we obtain
\eq{2.8}{
 E_0(s)&=-\frac1{2R}\zeta(s), &
 Q_{\rm vac}(s)&=\frac e2\eta(s).
}
For the Coulomb potential the radial pencil admits a constant matrix diagonalization. One of the reduced second-order equations has the form
\eq{2.4}{
 \mathcal L_{\gamma,\ep}(p)&=-\frac{d^2}{dr^2}
 +\frac{\gamma(\gamma+1)}{r^2}
 -\frac{2\ep\alpha\sqrt{p^2+m^2}}r,\\\nn
 \mathcal L_{\gamma,\ep}(p)u&=p^2u,\qquad
 \gamma=\sqrt{\nu^2-\alpha^2}.
}
The physical combination still satisfies the first-order Dirac system and the bag condition. From here on we parametrize the signed energy by $\epsilon E(p)$, where $E(p)=\sqrt{p^2+m^2}$ is positive for real $p$. In the diagonalized basis, the solution regular at $r=0$ is expressed in terms of the Kummer function $M(a,b,x)={}_1F_1(a;b;x)$ and the function with shifted parameters $M(a+1,b+2,x)$ via the first-order system \Eq{g:radial}. Transforming back to $(G,F)^T$ and evaluating \Eq{eq:mit_bag_radial} at $r=1$ gives, up to an energy-independent overall normalization factor, the characteristic (mode-generating) function
\eq{2.10}{
 \Phi_{\sigma,\ep,\nu}(p)&=e^{-ip}
 [M(a,b,x)+q_{\sigma,\ep,\nu}(p)M(a+1,b+2,x)],\\\nn
 a&=\gamma+i\ep\alpha E(p)/p,\quad b=2\gamma,\quad x=2ip,\\\nn
 q_{\sigma,\ep,\nu}(p)&=\frac{m+\sigma\ep\nu E(p)/\gamma}{2\gamma+1}.
}
Note that $M$ with arguments denotes the Kummer function, not the physical mass $M$. The zeros of the full combination $\Phi_{\sigma,\ep,\nu}$ determine the radial levels. The apparent $p=0$ singularity is understood by the regular limit. Define
\eq{2.11}{
 \Phi_{\ep,\nu}(p)&=\prod_{\sigma=\pm1}\Phi_{\sigma,\ep,\nu}(p),&
 \Phi_\nu(p)&=\prod_{\ep=\pm1}\Phi_{\ep,\nu}(p).
}
The first product combines the two values $\ka=\pm\nu$ at fixed energy sign. The second combines both energy signs. Each channel still carries the magnetic degeneracy $2\nu$. Applying Kummer's transformation at $p=i\xi$, $\xi\ge m$, gives
\eq{2.13}{
 \Phi_{\sigma,\ep,\nu}(i\xi)&=e^{-\xi}\big[M(a_\ep,b,2\xi)\\\nn
 &\qquad+q_{\sigma,\ep,\nu}(i\xi)
 M(a_\ep+1,b+2,2\xi)\big],\\\nn
 a_\ep&=\gamma-i\ep\chi,\quad
 \chi=\alpha\sqrt{1-m^2/\xi^2},\\\nn
 q_{\sigma,\ep,\nu}(i\xi)&=
 \frac{m+i\sigma\ep\nu\sqrt{\xi^2-m^2}/\gamma}{2\gamma+1}.
}
In particular $\Phi_{-,\nu}(i\xi)=\overline{\Phi_{+,\nu}(i\xi)}$. Let $\lambda$ denote the positive magnitude of the dimensionless energy, so that the signed energy is $\ep\lambda$. We define
\[
 p(\lambda)=
 \begin{cases}
 \sqrt{\lambda^2-m^2},&\lambda\ge m,\\
 i\sqrt{m^2-\lambda^2},&0<\lambda<m.
 \end{cases}
\]
We continue the relation $E(p(\lambda))=\lambda$ from the positive real axis. In the rotation of \Eq{g:contour} the upper imaginary axis $\lambda=iy$, $y>0$, gives $p=i\xi$ with $\xi=\sqrt{y^2+m^2}$. The lower axis gives the conjugate contribution. Hence, including gap levels,
\eq{2.17}{
 \zeta(s)&=\frac{\sin\pi s}{\pi}\sum_\nu2\nu\int_m^\infty\dd\xi\,
 (\xi^2-m^2)^{-s}\pa_\xi\ln\Phi_\nu(i\xi),
}
\eq{2.18}{
 \eta(s)&=\frac{\cos(\pi s/2)}{\pi i}\sum_\nu2\nu\\\nn&\qquad\times
 \int_m^\infty\dd\xi\,(\xi^2-m^2)^{-s/2}
 \pa_\xi\ln\frac{\Phi_{-,\nu}(i\xi)}{\Phi_{+,\nu}(i\xi)}.
}
The conjugate logarithms are continued continuously along the contours, without phase jumps.

\subsection{The auxiliary separation of masses}
%
For the point source we cannot simply insert $-\alpha/r$ into all the smooth-field integrals. For example, $I_{\nabla}$ diverges at the origin. We shall instead read off the heat-kernel coefficients from the poles of the spectral functions. To distinguish the powers of mass coming from the exponential in \Eq{g:mellin} from those already present in the coefficients, we temporarily use two masses.

We solve the radial problem once at mass $m_p$. We then vary only the spectral weight by replacing $\lambda_J^2$ by $\lambda_J^2+\Delta$, where $\Delta=m_g^2-m_p^2$. Keeping each level in its original sign sector, we define
\eq{split:sector}{
 \zeta_\ep(q;m_g,m_p)&=
 \sum_{{J}:\,\ep\lambda_{J}(m_p)>0}
 [\lambda_{J}(m_p)^2+\Delta]^{-q},\\\nn
 \zeta(s;m_g,m_p)&=\zeta_+(s;m_g,m_p)+\zeta_-(s;m_g,m_p),\\\nn
 \eta(s;m_g,m_p)&=\zeta_+(s/2;m_g,m_p)\\\nn
 &\quad-\zeta_-(s/2;m_g,m_p).
}
This prescription leaves the eigenfunctions and the position of each zero of the mode-generating function in the $p$ plane unchanged. Indeed $\lambda_{J}(m_p)^2+\Delta=p_{J}^2+m_g^2$. It also explains why only one mass occurs in the exponential multiplying the reduced heat trace. For each eigenvalue we have
\[
 e^{-t(\lambda_{J}^2+\Delta)}
 =e^{-tm_g^2}e^{-t(\lambda_{J}^2-m_p^2)}.
\]
Taking the sum and difference of the two traces in \Eq{g:heat} and applying the Mellin transform gives
\eq{2.21}{
 \Gamma(s)\zeta(s;m_g,m_p)&=\int_0^\infty\dd t\,t^{s-1}e^{-tm_g^2}K_E(t;m_p),\\\nn
 \Gamma(s/2)\eta(s;m_g,m_p)&=\int_0^\infty\dd t\,t^{s/2-1}e^{-tm_g^2}K_Q(t;m_p).
}
Thus the coefficients $a_n^{E,Q}(m_p)$ do not depend on $m_g$.

The same separation can be followed through the contour rotation. Take $m_g\ge m_p$ and write $\lambda=iy$, $\xi=\sqrt{y^2+m_p^2}$. The shifted square is now $\Delta-y^2=m_g^2-\xi^2$. For $m_p<\xi<m_g$ the weights on the two sides of the imaginary axis agree. For $\xi>m_g$ they acquire the phases $e^{\mp i\pi q}$. In the energy sum the equal weights cancel by the opposite orientations of the contours. Their difference above $m_g$ gives the sine factor in
\eq{split:energy}{
 \zeta(s;m_g,m_p)&=\frac{\sin\pi s}{\pi}\sum_\nu2\nu
 \int_{m_g}^\infty\dd\xi\,(\xi^2-m_g^2)^{-s}\\\nn
 &\qquad\times\pa_\xi\ln\Phi_\nu(i\xi;m_p).
}
In the charge the relative sign of the two sectors reverses this cancellation. Writing
\[
 D_\nu(\xi)=\pa_\xi\ln
 \frac{\Phi_{-,\nu}(i\xi;m_p)}{\Phi_{+,\nu}(i\xi;m_p)}
\]
we obtain
\eq{split:charge}{
 \eta(s;m_g,m_p)&=\frac1{\pi i}\sum_\nu2\nu
 \bigg[\int_{m_p}^{m_g}\dd\xi\,
 (m_g^2-\xi^2)^{-s/2}D_\nu(\xi)\\\nn
 &+\cos\frac{\pi s}{2}\int_{m_g}^\infty\dd\xi\,
 (\xi^2-m_g^2)^{-s/2}D_\nu(\xi)\bigg].
}
For the convergent remainder at $s=0$ the two intervals join with unit weight. Omitting the first interval would leave a spurious dependence on the lower limit $m_g$. For $m_g=m_p=m$ the first interval shrinks to zero and we recover \Eq{2.17} and \Eq{2.18}. We evaluate the charge at equal masses below.

For the energy we first increase $m_g$ at fixed $m_p$. Inserting a term of order $t^n$ from \Eq{g:heat} into \Eq{2.21} and changing variables to $u=tm_g^2$ gives the factor $\Gamma(s+n-3/2)m_g^{3-2s-2n}$. At $s=-1/2$ the power is $4-2n$, so the terms through $n=2$ give
\eq{2.29}{
 \zeta^{\rm div}_{\le2}(s;m_g,m_p)
 &=\frac1{(4\pi)^{3/2}\Gamma(s)}\sum_{n\le2}a_n^E(m_p)\\\nn
 &\quad\times\Gamma(s+n-3/2)m_g^{3-2s-2n}.
}
On setting $m_g=m_p=m$, \Eq{2.29} gives the $n\le2$ part of \Eq{g:div}. In the point-charge calculation we use the superscript $[2]$ for intermediate results obtained by subtracting only these orders. In particular,
\[
 \zeta^{[2]}=\lim_{s\to-1/2}
 \left[\zeta(s)-\zeta^{\rm div}_{\le2}(s)\right].
\]
This step alone does not impose the physical normalization. For example, a term proportional to $m_p^2$ in $a_3^E$ contributes as $m_p^2/m_g^2$. It vanishes at fixed $m_p$ but remains constant for equal masses. We therefore determine the remaining nondecreasing terms in the simultaneous large-mass limit in Sec.~\ref{T10}.

\section{\label{T3}Asymptotic subtractions for energy and charge}
Each expression in \Eq{2.17} and \Eq{2.18} contains a radial integral inside an angular momentum sum. Convergence of the integral for every fixed $\nu$ alone would give no bound on the sum. We therefore examine both large $\xi$ at fixed $\nu$ and large $\nu$ at fixed $z=\xi/\nu$. For the energy we write
\eq{3.2}{
 \zeta^{\rm as}(s)&=\frac{\sin\pi s}{\pi}\sum_\nu2\nu
 \int_m^\infty\dd\xi\,(\xi^2-m^2)^{-s}\pa_\xi[\ln\Phi_\nu]^{\rm as},\\\nn
 \mathcal R_{E,\nu}(\xi)&=\ln\Phi_\nu(i\xi)-[\ln\Phi_\nu]^{\rm as}(\xi).
}
Here $\mathcal R_{E,\nu}(\xi)$ is the subtracted remainder of the logarithm of the energy characteristic function in channel $\nu$. Removing the large-$\nu$ and large-$\xi$ asymptotic contributions through the orders specified below makes the radial integral of its derivative and the angular sum convergent directly at $s=-1/2$, defining the numerical remainder $\zeta^{\rm num}$. After subtracting the heat-kernel terms through $n=2$ we have
\eq{3.1}{
 \zeta^{[2]}&=\zeta^{\rm num}+\zeta^{\rm an,[2]},\\\nn
 \zeta^{\rm an,[2]}&=\lim_{s\to-1/2}[\zeta^{\rm as}-\zeta^{\rm div}_{\le2}],\\\nn
 \zeta^{\rm num}&=-\frac2\pi\sum_\nu\nu\int_m^\infty\dd\xi\,
 \sqrt{\xi^2-m^2}\,\pa_\xi\mathcal R_{E,\nu}.
}
Only after the complete normalization is applied will we call the result $\zeta^{\rm ren}$. Additional terms in the auxiliary asymptotic logarithm are allowed if added back in the analytic part.

The energy depends on the product of the two conjugate factors, whereas their ratio retains the phase needed for the charge. We put
\eq{3.6}{
 \mathcal R_{Q,\nu}&=\ln\frac{\Phi_{-,\nu}}{\Phi_{+,\nu}}
 -\left[\ln\frac{\Phi_{-,\nu}}{\Phi_{+,\nu}}\right]^{\rm as},\\\nn
 \eta^{\rm num}(s)&=\frac{\cos(\pi s/2)}{\pi i}\sum_\nu2\nu\\\nn
 &\qquad\times\int_m^\infty\dd\xi\,(\xi^2-m^2)^{-s/2}\pa_\xi\mathcal R_{Q,\nu}.
}
Define $\eta^{\rm as}(s)$ by replacing $\mathcal R_{Q,\nu}$ in this formula by the subtraction logarithm, so that $\eta=\eta^{\rm num}+\eta^{\rm as}$. How many terms are needed? Under $\xi=\nu z$, the factor $\dd\xi$ cancels the inverse power of $\nu$ from $\pa_\xi$. The degeneracy contributes one power of $\nu$, and the energy weight at $s=-1/2$ contributes another. The charge weight at $s=0$ is unity. Thus a term of order $\nu^{-k}$ gives powers $\nu^{2-k}$ and $\nu^{1-k}$, respectively. We retain terms through $k=3$ in both cases. In the charge logarithm the order $k=1$ cancels between the Kummer and bag contributions. With $t=(1+z^2)^{-1/2}$ and $\chi$ defined in \Eq{2.13} (retained exactly),
\eq{3.8}{
 \left[\ln\frac{\Phi_{-,\nu}}{\Phi_{+,\nu}}\right]^{\rm as}
 &=4i\chi\operatorname{arsinh}z
 +\frac{2i\chi}{\nu^2}A_2+\frac{2i\chi}{\nu^3}A_3,\\\nn
 A_2&=zt\left[\alpha^2-mt^2+(1-t^2)
 \left(\tfrac16+\tfrac{t^2}4-\tfrac{\chi^2}3\right)\right],\\\nn
 A_3&=zt^4\left[m-\tfrac{1-t^2}2\right]
 \left[m+\tfrac32t^2\right].
}
The derivation follows from the Riccati recursion in Appendix~\ref{TE}; expanding $\chi$ would introduce artificial inverse powers near the lower radial endpoint. All the terms vanish at $\xi=m$. The $k=3$ term is retained as a convergence check; it contributes neither pole nor constant at $s=0$.

\section{\label{T4}Analytic continuation of the energy zeta function}
The uniform expansion of Temme and Veling \cite{temm22-33-1221} gives the large-parameter expression with $a=\gamma-i\chi$, $b=2\gamma$, $x=2\xi$, $\chi=\alpha\sqrt{1-m_p^2/\xi^2}$. Its precise form is recalled in Appendix~\ref{TA}. The radial integral extends to arbitrarily large $z$. An expansion valid at each fixed $z$ can therefore fail under the integral. We keep the gamma functions and the accompanying logarithm together in $\mathcal L_{1,\nu}$ and expand the remaining terms in $\mathcal L_{2,\nu}$,
%
\eq{4.2}{
 [\ln\Phi_\nu]^{\rm as}(\xi)&=\mathcal L_{1,\nu}(\xi)+\mathcal L_{2,\nu}(\xi),\\\nn
 \mathcal L_{1,\nu}&=4\Rea\left[\ln\frac{\Gamma(b)}{\Gamma(a)}-(b-a)\ln x\right]
 +C_\nu+B_\nu,\\\nn
 \mathcal L_{2,\nu}&=2\Rea\sum_{\sigma=\pm1}\mathcal T_3
 [x/2-x A_T+\ln f_0+U
 \\\nn &~~~~~~~~~~~~~~~~~~~~+\ln(1+Q_\sigma)]-B_\nu.
}
Here $A_T$ is Temme's action, $U$ its logarithmic series, $Q_\sigma$ the boundary factor (Appendix~\ref{TA}), and $\mathcal T_3$ is the expansion at fixed $z$ through $\nu^{-3}$. The additions are
\eq{4.3}{
 \gamma_3&=\nu-\frac{\alpha^2}{2\nu}-\frac{\alpha^4}{8\nu^3},\\\nn
 B_\nu&=4\gamma_3\ln\frac\xi\nu+\frac{2\alpha^2m_p^2}{\nu\xi^2},\quad
 C_\nu=\frac{\alpha^2m_p^2}{\nu^2\xi^2}.
}
The same $B_\nu$ enters with opposite signs. It cancels in the sum but rearranges the large-$\xi$ terms so that we can treat the two parts separately. We include $C_\nu$ only once. In particular $\mathcal L_{2,\nu}=\sum_{p,k}\nu^{-k}\alpha^p h_{p,k}(z;m_p)$, with the seven nonzero coefficient functions listed in Appendix~\ref{TB}.

\subsection{The retained logarithm}
Up to radial constants, the first term takes the simple form
\eq{4.6}{
 \mathcal L_{1,\nu}&=-4(\gamma-\gamma_3)\ln\xi+\mathcal U_\nu(v),\quad
 v=m_p^2/\xi^2,\\\nn
 \mathcal U_\nu(v)&=\Psi_\nu(v)-\Psi_\nu(0)
 +(2\alpha^2/\nu+\alpha^2/\nu^2)v,\\\nn
 \Psi_\nu(v)&=-4\Rea\ln\Gamma(\gamma-i\alpha\sqrt{1-v}).
}
The two compensating terms in \Eq{4.6} have distinct roles. At fixed $v$ the first two inverse powers in the Stirling expansion of $\Psi_\nu(v)-\Psi_\nu(0)$ are $-2\alpha^2v/\nu$ and $-\alpha^2v/\nu^2$. The first cancels against the rational term in $B_\nu$. The second is canceled by $C_\nu$. To check the radial endpoint independently, differentiate at $v=0$. With $\psi$ the digamma function we find
\[
 d_{\nu,1}=\Psi_\nu'(0)=2\alpha\Ima\psi(\gamma-i\alpha).
\]
The two expansions are
\begin{widetext}
\eq{4.12}{
 \mathcal U_\nu(v)&=-\frac{(\alpha^2+\alpha^4)v+\alpha^4v^2}
 {3\nu^3}+O(\nu^{-4}),\qquad \nu\to\infty,\nonumber\\
 \mathcal U_\nu(m_p^2/\xi^2)
 &=\left(d_{\nu,1}+\frac{2\alpha^2}{\nu}
       +\frac{\alpha^2}{\nu^2}\right)\frac{m_p^2}{\xi^2}
       +O(\xi^{-4}),\qquad \xi\to\infty.
}
\end{widetext}
In particular, $\mathcal U_\nu(v)=O(v\nu^{-3})$ uniformly for $0\leq v\leq1$ at large $\nu$. The magnetic weight $2\nu$ therefore leaves a convergent $O(\nu^{-2})$ sum. The radial decay gives convergence at $s=-1/2$ as well. Without $C_\nu$, \Eq{4.3}, an uncanceled $-\alpha^2v/\nu^2$ would remain. The coefficient of $\ln\xi$ has a separate cancellation, since $\gamma-\gamma_3=O(\nu^{-5})$. Let $Z_j(s)$ be the contribution of $\mathcal L_{j,\nu}$ to \Eq{3.2} with spectral mass $m_g$, so $\zeta^{\rm as}=Z_1+Z_2$. For the logarithmic derivative the substitution $x=m_g^2/\xi^2$ reduces the radial integral to
\[
 \int_{m_g}^\infty\frac{\dd\xi}{\xi}(\xi^2-m_g^2)^{-s}
 =\frac{m_g^{-2s}}2\Gamma(s)\Gamma(1-s)
\]
for $0<\Re s<1$. The reflection formula cancels the sine in the spectral weight. The remaining sum can be expanded by the binomial theorem because $|\alpha|<1$. Writing
\eq{4.13}{
 \widehat G(\alpha)&=\sum_{\nu=1}^\infty\nu(\gamma-\gamma_3)\\\nn
 &=\sum_{r=3}^\infty\binom{1/2}{r}(-\alpha^2)^r\zeta_{\rm R}(2r-2),
}
we obtain
\eq{4.14}{
 Z_1(s)&=-4\widehat G(\alpha)m_g^{-2s}+Z_1^{\rm reg}(s),\\\nn
 Z_1^{\rm reg}(s)&=\frac{\sin\pi s}{\pi}\sum_\nu2\nu
 \int_{m_g}^\infty\dd\xi\,(\xi^2-m_g^2)^{-s}\pa_\xi\mathcal U_\nu(v).
}
The latter sum and integral converge for $-1<\Re s<1$. Integration by parts at $s=-1/2$ gives (both endpoint terms vanish)
\eq{4.17}{
 &Z_1^{\rm reg}(-1/2;m_g,m_p,\alpha)\\\nn
 &=\frac2\pi\sum_\nu\nu\int_0^\infty\dd\omega\,
 \mathcal U_\nu\left(\frac{m_p^2}{m_g^2+\omega^2}\right).
}
This decreases for $m_g\to\infty$ at fixed $m_p$; on the physical diagonal it is exactly $mZ_1^{\rm reg}(-1/2;1,1,\alpha)$. In contrast, the first term of \Eq{4.14} is removed by the heat-kernel subtraction.

The distinction between the two limits is visible without a numerical integration. At fixed $m_p$, put $\omega=m_gu$ and use the small-$v$ expansion in \Eq{4.12}. Since $\int_0^\infty\dd u/(1+u^2)=\pi/2$,
\eq{ret:limit}{
 Z_1^{\rm reg}(-1/2)&=\frac{m_p^2}{m_g}\sum_\nu\nu
 \left(d_{\nu,1}+\frac{2\alpha^2}{\nu}
 +\frac{\alpha^2}{\nu^2}\right)\\\nn
 &\quad+O(m_g^{-3}).
}
For equal masses the same change of variables gives $v=1/(1+u^2)$ irrespective of $m$. No truncation of the Taylor series about $v=0$ is justified near $u=0$ in this limit.

\subsection{Mellin representation of the expanded term}
The seven pairs $(p,k)$ that occur in the sum are $(0,-1),(0,1),(2,1),(0,2),(0,3),(2,3),(4,3)$. Changing variables to $z=\xi/\nu$ in each radial integral makes the angular weights explicit.

All sums over $(p,k)$ below run over this set. Define
\eq{4.22}{
 Z_2(s)&=\sum_{p,k}\alpha^p Z_{p,k}(s),\nonumber\\
 Z_{p,k}(s)&=\frac{\sin\pi s}{\pi}
 \sum_{\nu=1}^\infty2\nu^{1-k-2s}
 \int_{m_g/\nu}^\infty dz\,
 \left(z^2-\frac{m_g^2}{\nu^2}\right)^{-s}
 \\\nn&~~~~~~~~~~~~~~~~~~~~~~~\times\partial_z h_{p,k}(z;m_p).
}

The lower limit $m_g/\nu$ still couples the radial integration to the angular sum. A Mellin transform separates them. It represents each derivative as a superposition of powers $z^{-w}$. For each power the integral can be done explicitly and the remaining sum is a Riemann zeta function. We use the normalized transforms
\eq{4.23}{
 M_{p,k}(w)&=\frac{\int_0^\infty\dd z\,z^{w-1}\pa_z h_{p,k}(z;m_p)}
 {\Gamma((w+1)/2)},\\\nn
 &-1<\Re w<0,
}
listed in Appendix~\ref{TC}.

The inverse Mellin formula reads
\eq{4.24}{
 \pa_z h_{p,k}(z)&=\frac1{2\pi i}\int_{c-i\infty}^{c+i\infty}\dd w\,
 \Gamma\!\left(\frac{w+1}{2}\right)\\\nn
 &\quad\times M_{p,k}(w)z^{-w},\qquad -1<c<0.
}

With $\rho_\nu=m_g/\nu$, the radial integral of the inverse Mellin power is
\eq{4.25}{
 &\int_{\rho_\nu}^\infty\dd z\,(z^2-\rho_\nu^2)^{-s}z^{-w}\\\nn
 &\qquad=\frac{\rho_\nu^{1-2s-w}}2
 \frac{\Gamma(1-s)\Gamma(s+(w-1)/2)}{\Gamma((w+1)/2)}.
}

Initially $\Re s<1$ and $\Re( w+2s)>1$. The denominator cancels the gamma factor in \Eq{4.24}. Using $\sin(\pi s)\Gamma(1-s)=\pi/\Gamma(s)$ and continuing each radial integral in $s$, we obtain \Eq{4.22} in the form
%
\eq{4.26}{
 Z_{p,k}(s)
 =\frac1{2\pi i\,\Gamma(s)}\sum_{\nu=1}^{\infty}
 \int_{c-i\infty}^{c+i\infty}d w\,
 \Gamma\!\left(s+\frac{ w-1}{2}\right)
\\\nn~~~~\times M_{p,k}( w)m_g^{1-2s- w}\nu^{ w-k}.
}
For each fixed $\nu$, the beta integral \Eq{4.25} is initially evaluated with $1-2\Re s<c<0$ and $\Re s<1$, then continued to sufficiently large $\Re s$ on the same line $-1<c<0$. The entire angular dependence in \Eq{4.26} is $\nu^{ w-k}$. To perform the sum, move the contour once to a fixed line $c_A$,
\eq{4.27}{
 -3<c_A<-2,\qquad 1-2\Re s<c_A.
}
No pole is crossed: the gamma poles lie to the left of $c_A$, and the normalized transforms $M_{p,k}$ have no poles between $c_A$ and $c$. The angular sum now converges for every retained $k$ and we can use
\eq{4.28}{
 \sum_{\nu=1}^\infty\nu^{ w-k}
 =\zeta_{\rm R}(k- w),\qquad \Re w<k-1
}
inside the $ w$-integral.

In particular the most restrictive term is $k=-1$. Summing on the original Mellin line would require a prescription for a divergent series even when each radial integral exists. Moving the contour before summation gives
\eq{4.29}{
 \mathcal I_2(s)&=\sum_{p,k}\frac{\alpha^p}{2\pi i\Gamma(s)}
 \int_{c_A-i\infty}^{c_A+i\infty}\dd w\,
 \Gamma\!\left(s+\frac{w-1}2\right)\\\nn
 &\hspace{10mm}\times M_{p,k}(w)\zeta_{\rm R}(k-w)m_g^{1-2s-w}.
}
For continuation towards $s=-1/2$ on this line the moving gamma poles $w_n=1-2s-2n$ cross for $n=0,1,2$ and give
\eq{4.31}{
 R_{p,k,n}&=\frac{2\alpha^p(-1)^n m_g^{2n}}{n!\Gamma(s)}
 M_{p,k}(w_n)\zeta_{\rm R}(k-w_n),\\\nn
 Z_2(s)&=\mathcal I_2(s)+\sum_{p,k}\sum_{n=0}^2 R_{p,k,n}(s).
}
The Laurent coefficient $P_2$ of the pole at $s=-1/2$ is
\eq{4.34}{
 P_2=\frac1\pi\bigg[&-\frac{m_g^4}6+(2\alpha^2-m_p-1/3)m_g^2
 -2\alpha^2m_p^2-\frac{\alpha^2}3\\\nn
 &+\frac{2m_p^3}3+\frac{2m_p^2}3-\frac{m_p}{15}-\frac1{63}\bigg].
}
There is no double pole. In particular $M_{4,3}(2)=0$; order $\alpha^4$ contributes to the finite part only. We give the evaluation of the finite residues in Appendix~\ref{TD}. The distinction between continuation in $s$ and a shift of the Mellin contour at fixed $s$ is important for the mass subtraction.

\subsection{Finite part and the mass subtraction}
We write $Z_2(-1/2+\rho)=P_2/\rho+Z_2^{\rm reg}+O(\rho)$. The integral on $c_A$ is regular at $\rho=0$. The three moving poles arrive at $w=2,0,-2$, respectively, so their finite parts carry the powers $1,m_g^2,m_g^4$.
\begin{widetext}
The convergent Mellin integral needed for the regular part is
\eq{4.35}{
 Z_2^{\rm reg,num}:=\mathcal I_2(-1/2)=-\frac1{4\pi i\sqrt\pi}
 \sum_{p,k}\alpha^p\int_{c_A-i\infty}^{c_A+i\infty}d w\,
 \Gamma\left(\frac{ w}{2}-1\right)M_{p,k}( w)
 \zeta_{\rm R}(k- w)m_g^{2- w}.
}
For example, take $c_A=-5/2$; the integrand has no poles on that line and decays exponentially as $|\Im w|\to\infty$. The complete regular coefficient is
\eq{4.36}{
 Z_2^{\rm reg}&=Z_2^{\rm reg,an}+Z_2^{\rm reg,num},\nonumber\\
 Z_2^{\rm reg,an}&=\frac1\pi\left[
 m_g^4r_4(\alpha,m_p)+m_g^2r_2(\alpha,m_p)+r_0(\alpha,m_p)
 \right].
}
\end{widetext}
The explicit coefficients $r_4,r_2,r_0$ are displayed in Appendix~\ref{TD}.

\paragraph{Checks.}
An independent Mathematica Laurent expansion of the $n=2$ residue reproduces both $-m_g^4/(6\pi)$ and the coefficient $r_4$ in \Eq{D.1}. The contour integral gives the same value on $c_A=-5/2$ and $c_A=-9/4$. For $(m_g,m_p,\alpha)=(0.6,0.4,0.3)$,
\eq{4.37}{
 P_2&=-0.05500596934770940132,\nonumber\\
 Z_2^{\rm reg,num}&=-0.05966091809653016954,\nonumber\\
 Z_2^{\rm reg,an}&=0.29363153715551705816,\nonumber\\
 Z_2^{\rm reg}&=0.23397061905898688862.
}
The separate integral and explicit terms depend on the chosen contour strip; their sum, the Laurent coefficient $Z_2^{\rm reg}$, is unchanged.

\subsubsection{\label{T431}The nondecreasing part of \texorpdfstring{$Z_2$}{Z2}}
At fixed $m_p$ and $\alpha$ we collect all terms which grow or remain constant as $m_g\to\infty$. We denote this operation by $\operatorname{ND}_{m_g}$ and write
\eq{4.38}{
 Z_2^{\rm inf}(m_g,m_p,\alpha)
 =\operatorname{ND}_{m_g}Z_2^{\rm reg}(m_g,m_p,\alpha).
}
We calculate this directly from \Eq{4.36}. Its explicit polynomial is entirely nondecreasing. To extract the corresponding part of $\mathcal I_2(-1/2)$, move its line from $-3<c_A<-2$ to $2<c_+<3$. The crossed poles are at $ w=-2,0,1,2$; the integral on the new line is $O(m_g^{2-c_+})$ and decreases. Consequently,
\begin{widetext}
\eq{4.39}{
 Z_2^{\rm inf}
 ={}&Z_2^{\rm reg,an}
 +\frac1{2\sqrt\pi}\sum_{v\in\{-2,0,1,2\}}
 \operatorname*{Res}_{ w=v}\Biggl[
 \Gamma\left(\frac w2-1\right)\nonumber\\
 &\hspace{22mm}\times\sum_{p,k}\alpha^pM_{p,k}( w)
 \zeta_{\rm R}(k- w)m_g^{2- w}\Biggr].
}
The four residues are given in Appendix~\ref{TD}. Their polynomial terms cancel $r_4,r_2,r_0$, giving
\eq{4.40}{
 Z_2^{\rm inf}
 ={}&\frac{m_g^4}{3\pi}
 \left(\ln\frac{m_g}{2}+\frac14\right)
 +\frac{2m_g^2}{\pi}
 \left(m_p+\frac13-2\alpha^2\right)
 \left(\ln\frac{m_g}{2}+\frac12\right)\nonumber\\
 &+m_g\left(m_p^2+m_p-\alpha^2+\frac{\pi^2\alpha^4}{12}\right)
 +\frac{2D(m_p,\alpha)}\pi\left(\ln\frac{m_g}{2}+1\right),\\ \nn
 D(m_p,\alpha)
 ={}&2\alpha^2m_p^2+\frac{\alpha^2}{3}
 -\frac{2m_p^3}{3}-\frac{2m_p^2}{3}+\frac{m_p}{15}+\frac1{63}.
}
\end{widetext}
This calculation uses only $Z_2^{\rm reg}$ and its Mellin representation; no heat-kernel coefficients have been used.

Adding the retained term $-4\widehat G m_g$ replaces $-\alpha^2+\pi^2\alpha^4/12$ by $-4G(\alpha)$ in the coefficient of $m_g$, with $G$ defined in \Eq{5.6}. This supplies a direct comparison with the heat trace in the next section.

\section{\label{T5}Point-charge heat-kernel coefficients and energy}
\subsection{Heat-kernel coefficients}
We can now see the advantage of having kept the two masses distinct. At a single physical mass the residue would determine only one combination of three coefficients. From \Eq{2.29} the residue at $s=-1/2$ gives
\eq{5.2}{
 a_2^E-m_g^2a_1^E+\tfrac12 m_g^4a_0^E=-16\pi^2P_2.
}
The coefficients are independent of $m_g$, so comparison of powers in \Eq{4.34} yields
\eq{5.3}{
 a_0^E&=16\pi/3,\qquad a_{1/2}^E=0,\\\nn
 a_1^E&=16\pi(2\alpha^2-m_p-1/3),\\\nn
 a_2^E&=16\pi\left[2\alpha^2m_p^2+\frac{\alpha^2}3-\frac{2m_p^3}3
 -\frac{2m_p^2}3+\frac{m_p}{15}+\frac1{63}\right].
}
The half-integer coefficients follow by retaining the factor $\Gamma(s)$ on the left of \Eq{2.21}. Expanding the exponential on the right mixes the two half-integer coefficients at $s=0$. Explicitly,
\eq{5.4}{
 \operatorname*{Res}_{s=1}[\Gamma(s)\zeta(s)]
 &=\frac{a_{1/2}^{E}}{(4\pi)^{3/2}},\nonumber\\
 \operatorname*{Res}_{s=0}[\Gamma(s)\zeta(s)]
 &=\frac{a_{3/2}^{E}-m_g^2a_{1/2}^{E}}{(4\pi)^{3/2}}.
}
At $s=1$, both $\Gamma(s)Z_1(s)$ and $\Gamma(s)Z_2(s)$ are regular, so $a_{1/2}^{E}=0$. At $s=0$, the retained logarithm in $Z_1$ contributes $-4\widehat G(\alpha)$, whereas $Z_1^{\rm reg}(0)=0$. For $Z_2$, the crossed gamma poles are $n=0,1$; their combined residue gives
%
\eq{5.5}{
 \operatorname*{Res}_{s=0}[\Gamma(s)Z_2(s)]
 =m_p^2+m_p-\alpha^2+\frac{\pi^2\alpha^4}{12}.
}
Combining the two contributions gives
\eq{5.6}{
 a_{3/2}^E&=(4\pi)^{3/2}[m_p^2+m_p-4G(\alpha)],\\\nn
 G(\alpha)&=\frac{\alpha^2}4+\sum_{r=2}^\infty
 \binom{1/2}{r}(-\alpha^2)^r\zeta_{\rm R}(2r-2).
}
The continuation exhibits no logarithmic heat terms through the energy orders needed here. Setting $\alpha=0$ gives precisely the interior MIT bag coefficients of \cite{eliz98-31-1743}; the pure-bag pole is
\eq{5.8}{
 P_2\big|_{\alpha=0,m_g=m_p=m}
 &=\frac1\pi\left[-\frac{m^4}6-\frac{m^3}3+\frac{m^2}3
 -\frac m{15}-\frac1{63}\right].
}
The Coulomb-induced coefficients are particularly simple:
\eq{5.9}{
 a_{0,C}^E=a_{1/2,C}^E&=0,\\\nn
 a_{1,C}^E&=32\pi\alpha^2,\\\nn
 a_{3/2,C}^E&=-4(4\pi)^{3/2}G(\alpha),\\\nn
 a_{2,C}^E&=32\pi\alpha^2m_p^2+16\pi\alpha^2/3.
}
The integrable terms agree with the smooth formulas: $I_2=4\pi\alpha^2$ at $R=1$. The last mass-independent term agrees with the exterior finite part of $-4I_{\nabla}/3$, but this agreement is a result of the spectral calculation, not a reason to apply the smooth formula at the singular origin. The $G(\alpha)$ term is also specific to the origin. On the physical diagonal $P_{2,C}=-\alpha^2/(3\pi)$; in physical energy units the pole counterterm is $-\alpha^2/(6\pi R\rho)$, $\rho=s+1/2$.

\subsection{The intermediate subtraction through \texorpdfstring{$n=2$}{n=2}}
The pole at $s=-1/2$ cancels between the asymptotic contribution and \Eq{2.29}. The same subtraction also removes a finite part. Expanding \Eq{2.29}, we obtain for this finite part
\eq{5.15}{
 Z^{\rm inf}={}&\frac{a_0^E m_g^4}{16\pi^2}
 \left(\ln\frac{m_g}2+\tfrac14\right)
 -\frac{a_1^E m_g^2}{8\pi^2}\left(\ln\frac{m_g}2+\tfrac12\right)\\\nn
 &+\frac{a_{3/2}^E m_g}{8\pi^{3/2}}
 +\frac{a_2^E}{8\pi^2}\left(\ln\frac{m_g}2+1\right).
}
It agrees term by term with the nondecreasing fixed-$m_p$ contribution from \Eq{4.14}, \Eq{4.31} and the crossed Mellin poles. In particular on the physical diagonal the Coulomb-induced finite part is
\eq{5.17}{
 Z_C^{\rm inf}&=\frac{2\alpha^2m^2}\pi-4G(\alpha)m
 +\frac{2\alpha^2}{3\pi}\left(\ln\frac m2+1\right).
}
The first term already removes the bulk quadratic-mass gauge artifact. This particular subtraction does not make the energy tend to zero when both masses are increased. The pole cancels in $\zeta^{\rm an,[2]}$, leaving
\eq{6.10}{
 &\zeta^{\rm an,[2]}(m_g,m_p,\alpha)\\\nn
 &=Z_1^{\rm reg}(-1/2;m_g,m_p,\alpha)\\\nn
 &-\frac1{4\pi i\sqrt\pi}\sum_{p,k}\alpha^p
 \int_{c_+-i\infty}^{c_++i\infty}\dd w\,
 \Gamma\!\left(\frac w2-1\right)\\\nn
 &\hspace{8mm}\times M_{p,k}(w)\zeta_{\rm R}(k-w)m_g^{2-w},
}
where $2<c_+<3$. This is an expression for the energy analytical part involving only the retained gamma integral and the final Mellin contour.

\subsection{The numerical remainder at finite mass}
On the physical diagonal, the large-argument Kummer expansion gives the constant $r_{E,\nu}^\infty=\lim_{\xi\to\infty}\mathcal R_{E,\nu}$,
\eq{6.3}{
 r_{E,\nu}^\infty(\alpha)&=2\Rea\ln\left(1+\frac{\nu^2}{(\gamma-i\alpha)^2}\right)
\\\nn
 &\qquad+\frac1{6\nu}-\frac{7/720+\alpha^2/4}{\nu^3}.
}
The constant drops out of the derivative in \Eq{3.1}. Subtracting it first ensures that the surface term at infinity vanishes when we integrate by parts. With $[\mathcal R_{E,\nu}]_0=\mathcal R_{E,\nu}-r_{E,\nu}^\infty$ and $\omega=\sqrt{\xi^2-m^2}$ we obtain
\eq{6.6}{
 \zeta^{\rm num}&=\frac2\pi\sum_\nu\nu\int_m^\infty\dd\xi\,
 \frac\xi{\sqrt{\xi^2-m^2}}[\mathcal R_{E,\nu}]_0(\xi)\\\nn
 &=\frac2\pi\sum_\nu\nu\int_0^\infty\dd\omega\,
 [\mathcal R_{E,\nu}]_0(\sqrt{m^2+\omega^2}).
}
Both boundaries vanish before the integration by parts; in the last line $\omega=\sqrt{\xi^2-m^2}$. The exact real logarithm is evaluated using positive-argument Kummer functions,
\eq{6.7}{
 \ln\Phi_\nu(i\xi)={}&4\Rea\ln M(a,b,2\xi)-4\xi\\\nn
 &+2\Rea\sum_{\sigma=\pm1}\ln\left[1+q_\sigma
 \frac{M(a+1,b+2,2\xi)}{M(a,b,2\xi)}\right],\\\nn
 q_\sigma&=\frac{m+i\sigma\nu\omega/\gamma}{2\gamma+1}.
}
For the angular tail put $F_\nu=(2/\pi)\nu\int\dd\omega\,[\mathcal R_{E,\nu}]_0$; fit $F_\nu\sim\sum_{j=2}^6b_j\nu^{-j}$ and add $\sum_{j=2}^6 b_j\zeta_{\rm H}(j,N+1)$ to the finite sum. Arbitrary precision in the special functions avoids cancellation in the subtracted logarithm. Table~\ref{tab:finite-values} separates the two terms before the simultaneous large-mass subtraction. For example, at $m=3$ and $\alpha=0.5$ the analytical term is positive and much smaller than the numerical part. The sign of either term separately depends on the choice of asymptotic logarithm.

\subsection{\label{T64}Finite-mass numerical checks}
The convergent angular sums in \Eq{4.17}, evaluated with two different cutoffs and independently fitted tails, give
\eq{6.12}{
 Z_1^{\rm reg}(-1/2;1,1,0.3)&=-0.05466882520066112350\ldots,\nonumber\\
 Z_1^{\rm reg}(-1/2;1,1,0.5)&=-0.20473125989186515383\ldots.
}
The finite-mass angular sums use $N=72$, with Gauss--Legendre quadrature on geometrically separated radial intervals. We use 12 nodes per finite interval and 32 nodes on the compactified radial tail. At test points we increase these orders to 20 and 48, and the angular cutoff to 112. The change in $\zeta^{\rm num}$ is below $2\times10^{-6}$; changing the angular-tail fit from powers $2,\ldots,6$ to $2,\ldots,5$ changes the plotted values by less than $10^{-6}$. The special functions are evaluated with arbitrary precision before the subtractions are formed. The Mellin quadrature for $\zeta^{\rm an,[2]}$ is independently refined and reproduces the values below.
\begin{table*}[htbp]
 \centering
 \begin{tabular}{r r r r r r}\toprule
 $m$ & $\alpha$ & $\zeta^{\rm num}$ & $\zeta^{\rm an,[2]}$ &
 $\zeta^{[2]}$ & $E_0^{[2]}$\\\midrule
 0.03 & 0.5 & -0.031992 & 0.134775 & 0.102783 & -0.051392\\
 0.1 & 0.5 & -0.021362 & 0.087945 & 0.066583 & -0.033292\\
 1 & 0.3 & -0.315483 & 0.077782 & -0.237702 & 0.118851\\
 1.5 & 0.25 & -1.009275 & 0.105182 & -0.904093 & 0.452046\\
 3 & 0 & -6.913309 & 0.142138 & -6.771171 & 3.385586\\
 3 & 0.5 & -6.326038 & 0.260455 & -6.065583 & 3.032791\\
 \bottomrule\end{tabular}
 
 \caption{Intermediate heat-kernel subtraction, $E_0^{[2]}=-\zeta^{[2]}/(2R)$, with $R=\hbar=c=1$.
 The higher angular cutoff $N=112$ and refined radial quadrature
 are used. The energy has the fermionic factor $-1/2$.}
 \label{tab:finite-values}
\end{table*}
The changes under refinement estimate the numerical sensitivity at these points. They do not give a uniform error bound near $|\alpha|=1$. The figures below use these finite-mass evaluations with the new analytical correction; no new Kummer quadratures are needed for that change of normalization.

\section{\label{T7}Total vacuum charge of the point source}
\subsection{Analytical continuation}
For the charge we must follow the phase of the characteristic function. There is a simplification at $s=0$. Once the large-momentum terms have been subtracted, the radial integral of the phase derivative reduces to a difference of endpoint values. We first continue the subtracted terms analytically and then evaluate this difference. We retain the exact $\chi$ in \Eq{3.8}. With $y=\sqrt{\xi^2-m^2}$, $\mathcal H_\nu=\nu^2+m^2+y^2$, $A_\eta=(1+4\alpha^2)/6$, $B_\eta=1/12-m+\alpha^2/3$, the phase subtraction divided by $i$ is $d_{0,\nu}+d_{2,\nu}+d_{3,\nu}$, where
\eq{7.2}{
 d_{0,\nu}&=\frac{4\alpha y}{\sqrt{y^2+m^2}}
 \operatorname{arsinh}\frac{\sqrt{y^2+m^2}}\nu,\\\nn
 d_{2,\nu}&=2\alpha y\left[\frac{A_\eta}{\nu^2\mathcal H_\nu^{1/2}}
 +\frac{B_\eta+\alpha^2m^2/(3\nu^2)}{\mathcal H_\nu^{3/2}}
 -\frac{\nu^2}{4\mathcal H_\nu^{5/2}}\right],\\\nn
 d_{3,\nu}&=2\alpha y\left[\frac{m(m-1/2)}{\mathcal H_\nu^2}
 +\frac{(2m-3/4)\nu^2}{\mathcal H_\nu^3}
 +\frac{3\nu^4}{4\mathcal H_\nu^4}\right].
}
Integrating by parts for each channel initially at $0<\Re s<1$ gives
\eq{7.5}{
 \eta^{\rm as}(s)&=\sum_{k=0,2,3}Y_k(s),\\\nn
 Y_k(s)&=\frac{2s\cos(\pi s/2)}\pi\sum_\nu\nu
 \int_0^\infty\dd y\,y^{-s-1}d_{k,\nu}(y).
}
The boundary terms vanish in this strip. Each $d_{k,\nu}$ is $O(y)$ at the lower endpoint. At infinity $d_{0,\nu}$ grows logarithmically, $d_{2,\nu}$ stays bounded and $d_{3,\nu}$ decreases. An auxiliary angular factor $\nu^{-\delta}$ may be inserted to make the initial angular sums absolutely convergent in this radial strip and to regularize singularities introduced by splitting the expression into separate contributions. Such singularities must be tracked and the relevant contributions combined before removing the auxiliary regulator. The angular functions are continued to $\delta=0$ at generic $s$, before expanding at $s=0$.

The elementary radial integral is
\eq{7.6}{
 &\int_0^\infty dy\,y^{-s}(y^2+L)^{-p}
\\\nn&~ =\frac12 L^{(1-s)/2-p}
       \frac{\Gamma((1-s)/2)\Gamma(p+(s-1)/2)}{\Gamma(p)},
 \quad L>0.
}

Initially $\Re s<1$ and $\Re(s+2p)>1$. We use $\cos(\pi s/2)\Gamma((1-s)/2)=\pi/\Gamma((1+s)/2)$ after performing the radial integration.

Put
\eq{7.7}{
 \mathfrak E_r(q;m)&=\sum_{\nu=1}^\infty\nu^{2r+1}(\nu^2+m^2)^{-q},\\\nn
 C_\eta(s)&=\frac{8\alpha\Gamma(1+s/2)}{\sqrt\pi\Gamma((1+s)/2)}.
}
The sums converge for $\Re q>r+1$. For $m>0$ the Mellin representation follows by inserting the Mellin transform of $(1+m^2/\nu^2)^{-q}$ term by term.

\eq{7.8}{
 \mathfrak E_r(q;m)
 =\frac1{2\pi i\Gamma(q)}\int_{c-i\infty}^{c+i\infty}dw\,
       \Gamma(-w)\Gamma(q+w)m^{2w}
\\\nn~~~~~\times       \zeta_{\rm R}(2q+2w-2r-1).
}

Here $w$ is a Mellin variable; initially $\max\{-\Re q,r+1-\Re q\}<c<0$. During continuation the gamma and angular zeta poles are tracked before taking coincident-pole limits. Equivalently, for $|m|<1$,
\eq{7.9}{
 \mathfrak E_r(q;m)=\sum_{j=0}^\infty\frac{(-1)^j(q)_j}{j!}m^{2j}
 \zeta_{\rm R}(2q+2j-2r-1).
}
For larger $m$ choose an integer $N$ with $N+1>m$. Keep $\nu\le N$ in \Eq{7.7} unexpanded and replace $\zeta_{\rm R}(x)$ in \Eq{7.9} by $\zeta_{\rm H}(x,N+1)$ for the remaining sum. The expansion parameter in the tail is then bounded by $m^2/(N+1)^2<1$. The same procedure applies to the leading contribution before the integration over $u$ below. Using $\operatorname{arsinh}(\xi/\nu)/\xi=\int_0^1\dd u\, (\nu^2+u^2\xi^2)^{-1/2}$ gives
\eq{7.11}{
 Y_0(s)&=C_\eta(s)\mathcal J(s;m),\\\nn
 \mathcal J(s;m)&=\sum_{j=0}^\infty\frac{(-1)^j(s/2)_j m^{2j}}{j!(s+2j)}
 \zeta_{\rm R}(s+2j-1),\\\nn
 Y_2(s)&=C_\eta(s)\Big[\tfrac{A_\eta}2\mathfrak E_{-1}(s/2;m)
 +\tfrac{sB_\eta}2\mathfrak E_0(1+s/2;m)\\\nn
 &\quad+\tfrac{s\alpha^2m^2}6\mathfrak E_{-1}(1+s/2;m)
\\\nn
&\quad -\tfrac{s(1+s/2)}{12}\mathfrak E_1(2+s/2;m)\Big].
}

Finally,
\begin{widetext}
\eq{7.13}{
 Y_3(s)=\frac{2\alpha s}{\Gamma((s+1)/2)}\Bigg[{}&
       m\left(m-\frac12\right)\Gamma\left(\frac{s+3}{2}\right)
                         \mathfrak E_0\left(\frac{s+3}{2};m\right)\\ \nn
 &+\left(m-\frac38\right)\Gamma\left(\frac{s+5}{2}\right)
                         \mathfrak E_1\left(\frac{s+5}{2};m\right)
                         +\frac18\Gamma\left(\frac{s+7}{2}\right)
                         \mathfrak E_2\left(\frac{s+7}{2};m\right)\Bigg].
}
\end{widetext}
All three sums in \Eq{7.13} converge at $s=0$, since the summands then decrease as $\nu^{-2}$. The explicit factor $s$ therefore removes this contribution from the finite part. The same argument would fail for $Y_2$, where several angular sums have a pole.

The factors needed at the physical point are
\eq{7.14}{
 C_\eta(s)&=\frac{8\alpha}\pi[1+s\ln2+O(s^2)],\\ \nn
 \mathcal J(s;m)
 &=\frac{\zeta_{\rm R}(s-1)}s
     -\frac{s m^2}{2(s+2)}\zeta_{\rm R}(s+1)+O(s)\\ \nn
 &=-\frac1{12s}+\zeta_{\rm R}'(-1)-\frac{m^2}{4}+O(s),\\ \nn
 \mathfrak E_{-1}(s/2;m)&=\frac1s+\gamma_E+O(s),\\ \nn
 \mathfrak E_0(1+s/2;m)&=\frac1s+O(1),
 \\\nn\mathfrak E_1(2+s/2;m)&=\frac1s+O(1).
}
Here $\gamma_E$ is Euler's constant. The terms not displayed in the series for $\mathcal J$ are $O(s)$; they must not be discarded before identifying the $j=1$ product $s\zeta_{\rm R}(1+s)$. Likewise, the explicit factors $s$ multiplying the angular poles in \Eq{7.11} supply finite terms.

The separate contributions are

\eq{7.15}{
 Y_0(s)&=\frac{8\alpha}\pi\bigl[-\frac1{12s}+\zeta_{\rm R}'(-1)
 -\frac{\ln2}{12}-\frac{m^2}4\bigr]+O(s),\\\nn
 Y_2(s)&=\frac{8\alpha}\pi\bigl[\frac{1+4\alpha^2}{12s}
 +\frac{1+4\alpha^2}{12}(\gamma_E+\ln2)\\\nn
 &\hspace{18mm}+\frac{\alpha^2}6-\frac1{24}-\frac m2\bigr]+O(s).
}
Here $\gamma_E$ denotes Euler's constant. The terms linear in $\alpha/s$ cancel. Define
\eq{7.17}{
 \eta^{\rm as}(s)&=\frac{P_\eta}s+\eta^{\rm reg}(m)+O(s),\\\nn
 P_\eta&=\frac{8\alpha^3}{3\pi},\\\nn
 \eta^{\rm reg}(m)&=\frac{8\alpha}\pi[k_\eta(\alpha)-m/2-m^2/4],\\\nn
 k_\eta(\alpha)&=\zeta_{\rm R}'(-1)+\frac{\gamma_E}{12}-\frac1{24}
 +\alpha^2\left[\frac{\gamma_E+\ln2}3+\frac16\right].
}
The singular origin produces a pole, unlike the smooth case. Multiplying by $(\mu R)^s$ adds $P_\eta\ln(\mu R)$ to the finite part. The mass terms, including this finite coefficient, are not a physical charge.

\subsection{Dependence on the auxiliary masses}
To check the contribution of the finite interval in \Eq{split:charge}, we can start on the original contour, before rotation. Expanding $(\lambda^2+\Delta)^{-s/2}$ at fixed $m_p$ shifts the argument of the equal-mass function by even integers. Applying the same linear subtraction term by term gives
\eq{7.21}{
 \eta^{\rm as}(s;m_g,m_p)
 =\sum_{j=0}^\infty\frac{(-1)^j(s/2)_j}{j!}\Delta^j
                    \eta^{\rm as}(s+2j;m_p).
}
It is first applied where the expansion in $\Delta$ converges and then continued. The only additional finite term at $s=0$ comes from $j=1$, since
\eq{7.22}{
 \operatorname*{Res}_{t=2}\eta^{\rm as}(t;m_p)&=\frac{8\alpha}\pi,\\\nn
 -\frac{s\Delta}{2}\eta^{\rm as}(s+2;m_p)&=-\frac{4\alpha\Delta}\pi+O(s).
}
There are no poles at the positive even arguments $t=4,6,\ldots$. Thus the pole coefficient $P_\eta$ is unchanged and
\eq{7.23}{
 \eta^{\rm reg}_\alpha(m_g,m_p;\mu R)
 &=\frac{8\alpha}\pi\left[
       k_\eta(\alpha)-\frac{m_p}{2}+\frac{m_p^2}{4}
                    -\frac{m_g^2}{2}\right]
 \\\nn&~~~~~~~~~~~~~~~~~~~~~~~~~~      +P_\eta\ln(\mu R).
}
Setting $m_g=m_p=m$ and $\mu R=1$ reproduces \Eq{7.17}.

The term $-4\alpha\Delta/\pi$ comes from the residue at $s=2$. In particular, setting $s=0$ in the shifted weight before angular continuation would miss this finite term. The convergent remainder behaves differently, as we show below.

\paragraph{Checks of the continuation.}

At $m=0$ the angular functions reduce to ordinary Riemann zeta functions, and the complete expression simplifies to
\eq{7.26}{
 \eta^{\rm as}(s;0)&=C_\eta(s)\Bigg\{\frac{\zeta_{\rm R}(s-1)}s\\\nn
 &\quad+\zeta_{\rm R}(s+1)\Bigg[\frac{1+4\alpha^2}{12}\\\nn
 &\qquad+s\left(\frac{\alpha^2}{6}-\frac1{24}\right)-\frac{s^2}{24}\Bigg]\Bigg\}\\\nn
 &\quad+\frac{\alpha s(s-1)(s+1)(s+3)}{32}\zeta_{\rm R}(s+2).
}
Its direct Laurent expansion agrees with \Eq{7.17} at $m=0$.

For an independent numerical check of the radial integration, take $\alpha=0.6$, $m=0.7$, $s=0.4$ and retain $\nu=1,\ldots,4$. Direct quadrature of \Eq{7.5} and the beta-integral expressions \Eq{7.11}--\Eq{7.13} both give
\eq{7.27}{
 \sum_{k=0,2,3}Y_k(s)\big|_{\nu\leq4}
 =32.745112340855215847110\ldots,
}
with a difference below $4\times10^{-23}$. Continuing the full angular sums by a finite head and a Hurwitz zeta tail gives, at the same coupling and mass,
\eq{7.28}{
 P_\eta&=0.1833464944418634268058\ldots,\\ \nn
 \eta^{\rm reg}(0.7)&=-0.6402504864904662362018\ldots.
}
The finite coefficient is approached linearly in $s$:
\begin{center}
\begin{tabular}{c|r}
 $s$ & $\eta^{\rm as}(s)-P_\eta/s$\\ \hline
 $10^{-4}$ & $-0.6402784027065915$\\
 $10^{-6}$ & $-0.6402507656537046$
\end{tabular}
\end{center}
The same calculation was checked at $m=0,2,6$, including masses outside the convergence disk of \Eq{7.9}.

For the two-mass test used in the energy calculation, $(m_g,m_p,\alpha)=(0.6,0.4,0.3)$ and $\mu R=1$, we obtain
\eq{7.29}{
 P_\eta&=0.02291831180523292835072\ldots,\\ \nn
 \eta^{\rm reg}(m_g,m_p;1)
 &=-0.3406238825408443450956\ldots.
}
At $s=0.4$ and with $\nu\leq2$, the asymptotic part of the two-segment contour \Eq{split:charge} and the binomial continuation \Eq{7.21} give $6.065670981779599793\ldots$, agreeing within $8\times10^{-20}$. These checks test the radial integrations, the angular continuation and the additional gap segment separately.

\subsection{The finite endpoint sum}
At $s=0$ the radial weight in \Eq{3.6} becomes unity. After the asymptotic subtraction the derivative can be integrated directly in each angular momentum channel. Thus the numerical contribution is
\eq{8.2}{
 \eta^{\rm num}(0)&=\frac2\pi\sum_{\nu=1}^\infty\nu
 \left[\frac{\mathcal R_{Q,\nu}(\infty)}i
 -\frac{\mathcal R_{Q,\nu}(m)}i\right].
}
For clarity put $r_{Q,\nu}=\mathcal R_{Q,\nu}/i$. The exact product and the ratio $T$ are given in Appendix~\ref{TE}. At $\xi=m>0$, $\chi=0$ and $a=\gamma>0$. The Kummer functions in \Eq{2.13} have positive real parameters and argument, and $q=m/(2\gamma+1)>0$. Both angular-channel characteristic functions are therefore positive real numbers, fixing $\ln(\Phi_{-,\nu}(im)/\Phi_{+,\nu}(im))=0$ on the chosen continuous phase branch. Also, $\left[\ln\frac{\Phi_{-,\nu}}{\Phi_{+,\nu}}\right]^{\rm as}(m)=0$: every term of \Eq{3.8} is proportional to $\chi$, and its other factors remain finite at this endpoint, as explained after \Eq{3.8}. Hence
\eq{8.3}{r_{Q,\nu}(m;m,\alpha)=0.}
The same statement holds at the massless endpoint by continuity.

Writing $\omega=\sqrt{\xi^2-m^2}$ locally, to calculate the other endpoint, use the standard large-positive-$x$ Kummer expansion with fixed $\nu$:
\eq{8.4}{
 M(a,b,x)&\sim\frac{\Gamma(b)}{\Gamma(a)}e^x x^{a-b},\\\nn
 \frac{M(a+1,b+2,x)}{M(a,b,x)}&\sim\frac{b(b+1)}{a x}.
}
In \Eq{E.2}, $a\to\gamma-i\alpha$, $b=2\gamma$ and $x=2\xi$. The ratio in \Eq{E.1} and the bag product consequently satisfy
\eq{8.5}{
 T&\sim\frac{\gamma}{(\gamma-i\alpha)\xi},\\ \nn
 (1+mT)^2+\frac{\nu^2\omega^2}{\gamma^2}T^2
 &\longrightarrow 1+\frac{\nu^2}{(\gamma-i\alpha)^2}
       =\frac{2\gamma}{\gamma-i\alpha}.
}
Put
\eq{8.6}{
 \theta_\nu=\arctan\frac\alpha\gamma
            =\arcsin\frac\alpha\nu,
 \qquad \gamma=\sqrt{\nu^2-\alpha^2}.
}
The logarithmic difference of the exact characteristic functions has the asymptotics
\eq{8.7}{
 \frac{\ln\frac{\Phi_{-,\nu}(i\xi)}{\Phi_{+,\nu}(i\xi)}}i
 =4\alpha\ln(2\xi)
       -4\Ima\ln\Gamma(\gamma+i\alpha)
       -2\theta_\nu+o(1).
}
The log-gamma function is continued from its real value at $\alpha=0$. One must use this continuous $\Ima\ln\Gamma$, rather than reduce $\arg\Gamma$ modulo $2\pi$. The MIT bag condition survives in the term $-2\theta_\nu=-2\arcsin(\alpha/\nu)$ in \Eq{8.7} and \Eq{8.10}: the limiting bag factor $2\gamma/(\gamma-i\alpha)$ in \Eq{8.5} has phase $\theta_\nu$ and contributes minus twice this phase. The subtraction logarithm gives
\eq{8.8}{
 \frac{\left[\ln\frac{\Phi_{-,\nu}}{\Phi_{+,\nu}}\right]^{\rm as}(\xi)}i
 =4\alpha\ln\frac{2\xi}\nu
       +\frac{\alpha(1+4\alpha^2)}{3\nu^2}+o(1).
}
In particular, the third-order subtraction has zero limit at both radial endpoints and does not change \Eq{8.2}.

The common $4\alpha\ln(2\xi)$ cancels on subtraction. Thus the endpoint reduction gives
\eq{8.10}{
 \eta^{\rm num}(0)&=\frac2\pi\sum_{\nu=1}^\infty\nu g_\nu(\alpha),\\\nn
 g_\nu(\alpha)&=4\alpha\ln\nu-4\Ima\ln\Gamma(\gamma+i\alpha)
 -2\arcsin(\alpha/\nu)\\\nn
 &\qquad-\frac{\alpha(1+4\alpha^2)}{3\nu^2}.
}
Restoring the radius replaces $2\xi$ by $2R\xi_{\rm phys}$ in both logarithms. The cancellation therefore removes the radius, while the bag phase survives. Stirling's formula gives
\eq{8.13}{
 g_\nu&=\frac{c_4}{\nu^4}+\frac{c_6}{\nu^6}+O(\nu^{-8}),\\\nn
 c_4&=\frac{\alpha(16\alpha^4-1)}{30},\\\nn
 c_6&=\frac{\alpha(4\alpha^2+1)(24\alpha^4-6\alpha^2+5)}{315}.
}
\subsection{Summation and checks of the endpoint contribution}

Thus the magnetic-degeneracy-weighted sum behaves as $\sum_\nu\nu^{-3}$ and is absolutely convergent. For computation, retain $N$ exact angular modes and add a Hurwitz zeta tail:
\eq{8.14}{
 \eta^{\rm num}_\alpha(0)&=\frac2\pi\Bigg[\sum_{\nu=1}^N\nu g_\nu(\alpha)\\\nn
 &\quad+\sum_{j=2}^{j_{\max}}c_{2j}(\alpha)\zeta_{\rm H}(2j-1,N+1)\Bigg]\\\nn
 &\quad+O(N^{-2j_{\max}}).
}
The table below uses terms through $\nu^{-14}$ in the endpoint expansion. Increasing $N$ from $40$ to $80$ changes the tabulated values by less than $4\times10^{-23}$.

\paragraph{Weak coupling.}

As a check independent of the large-$\nu$ expansion, expand the exact endpoint function in $\alpha$ using polygamma functions at integer argument and then sum the coefficients. This gives
\begin{widetext}
\eq{8.15}{
 \eta^{\rm num}_\alpha(0)
 ={}&\frac{8\alpha}\pi\left[
       -\zeta_{\rm R}'(-1)-\frac{\gamma_E}{12}-\frac18\right]+\frac{2\alpha^3}\pi\left[\frac53-\zeta_{\rm R}(2)\right]
  +\frac{2\alpha^5}\pi\left[
       \frac{19}{8}\zeta_{\rm R}(4)-\frac85\zeta_{\rm R}(3)\right]
  +O(\alpha^7).
}
\end{widetext}
In particular, the linear coefficient is $-0.0195573711931985266\ldots$. Direct differentiation of the accelerated gamma-function sum reproduces the cubic and fifth-order coefficients as well. Charge conjugation and the free limit give
\eq{8.16}{
 \eta^{\rm num}_{-\alpha}(0)=-\eta^{\rm num}_\alpha(0),
 \qquad \eta^{\rm num}_0(0)=0.
}

The intermediate charge remainder values, before full finite normalization, for attractive Coulomb coupling $\alpha>0$, are
\begin{center}
\small\begin{tabular}{c|r|r}
 $\alpha$ & $\eta^{\rm num}_\alpha(0)$ & $Q^{\rm num}/e$\\ \hline
 $0.1$  & $-0.001937760911858$ & $-0.000968880455929$\\
 $0.3$  & $-0.004445241244743$ & $-0.002222620622371$\\
 $0.5$  & $ 0.006727095337262$ & $ 0.003363547668631$\\
 $0.6$  & $ 0.030780330951829$ & $ 0.015390165475915$\\
 $0.7$  & $ 0.085381268013529$ & $ 0.042690634006764$\\
 $0.9$  & $ 0.471166834458858$ & $ 0.235583417229429$\\
 $0.99$ & $ 1.260718245491118$ & $ 0.630359122745559$
\end{tabular}
\end{center}
Besides the zero at $\alpha=0$, a sign change is found at
\eq{8.17}{\alpha_*=0.43856219643828668957\ldots.}
The subcritical expression also has the finite limit
\eq{8.18}{
 \lim_{\alpha\uparrow1}\eta^{\rm num}_\alpha(0)
       =1.7810322757417696\ldots.
}
This is a limit from $\alpha<1$, rather than an evaluation of the critical-origin spectral problem.

The endpoint reduction can also be tested before carrying out the angular sum. For $\alpha=0.6$ and $\nu=1$, the exact determinant phase, followed continuously from $\xi=m$, gives
\begin{center}
\begin{tabular}{c|c|l}
 $m$ & $\xi$ & $r_{Q,1}(\xi;m,0.6)$\\ \hline
 $0.7$ & $10^2$ & $0.043111305493881$\\
 $0.7$ & $10^4$ & $0.043108046033038$\\
 $2$   & $10^2$ & $0.043134599836043$\\
 $2$   & $10^4$ & $0.043108048369794$
\end{tabular}
\end{center}
Both masses approach the same endpoint,
\eq{8.19}{g_1(0.6)=0.043108045706824143199\ldots.}
For $\nu=3$ the independently checked endpoint is $g_3(0.6)=0.000300383880172007572\ldots$. These checks use the exact Kummer functions and a continuously unwrapped phase; they do not use the endpoint gamma formula as the input to the determinant evaluation. The sign change concerns the finite remainder alone. The following step determines how this remainder enters the total charge.

\subsection{Heat trace and normalized charge}

For a smooth potential the factor $1/\Gamma(s/2)$ cancels the simple pole of the Mellin integral from a constant in the heat trace. The point source requires one more step. A term $L_Q\ln t$ gives a double pole, since $\int_0^1t^{s/2-1}\ln t\dd t=-4/s^2$. A simple pole therefore survives in $\eta(s)$. Matching the pole \Eq{7.17} and the finite part $\eta^{\rm reg}+\eta^{\rm num}$ in \Eq{2.21} gives, in units $R=1$,
\eq{point:hkQ}{
 a_0^Q=a_1^Q&=0,\qquad a_{1/2}^Q=32\sqrt\pi\alpha,\\\nn
 L_Q&=-P_\eta/2,\\\nn
 \frac{a_{3/2}^Q}{(4\pi)^{3/2}}&=\eta^{\rm num}+\eta^{\rm reg}
 +\frac{4\alpha m^2}{\pi}-\frac{P_\eta\gamma_E}{2}.
}
Here the $s=2$ residue is $8\alpha/\pi$ (also follows from the integrable $I_1=-2\pi\alpha$); the absence of the $s=1$ pole gives $a_1^Q=0$. The logarithm contributes $L_Qm^{-s}[\psi(s/2)-2\ln m]$ with expansion $-2L_Q/s-L_Q\gamma_E+O(s)$, fixing the last finite term. This is the reason a pole at zero can occur for the point charge although the power coefficient $a_1^Q$ vanishes. In particular the smooth-origin argument relying on regularity is not applied directly here.

Both the regular asymptotic term and the numerical endpoint constant are nondecreasing in the physical mass. The full subtraction is their sum (with the pole and the common scale term). Thus
\eq{8.20}{
 \eta^{\rm an}=-\eta^{\rm num}(0),\qquad
 \eta^{\rm ren}(0)=0,\qquad Q_{\rm vac}^{\rm ren}=0.
}
It is the complete normalized total charge in the stipulated subcritical vacuum, not a cancellation of unregularized mode counts. In conventional QED comparison one must match the source, the vacuum sector and the charge normalization. The local vacuum-polarization response need not vanish.

\section{\label{T10}Complete large-mass normalization}
We return to the energy. So far we have increased $m_g$ while holding the spectrum at fixed $m_p$. Increasing the physical mass also changes the spectrum. For example, a term $m_p^2/m_g$ vanishes in the first limit but grows linearly when $m_g=m_p=m$. We now determine which terms survive in this second limit. We write $A=\alpha^2$ in this section.

\subsection{The first terms beyond the heat subtraction}
At fixed $m_p$ the integral in \Eq{6.10} decreases as $m_g$ increases. To see what changes when the masses are set equal, we keep the dependence of each residue on $m_p$ explicit.
\begin{widetext}
For the Mellin integral in \Eq{6.10}, move the contour to the right. Then the first two crossed residues, including the factor $1/(2\sqrt\pi)$, give
\eq{10.1}{
 \frac{(1+12\alpha^2)m_p^2}{12m_g},\qquad
 \frac{11+84\alpha^2[1-30(m_p-1)m_p]-42m_p(3+20m_p^2)}
 {7560\pi m_g^2}.
}
\end{widetext}
They come from $ w=3,4$, respectively. Both decrease at fixed $m_p$. For the physical mass, the first becomes $(\alpha^2+1/12)m$, while the second starts with $-m/(9\pi)-\alpha^2/(3\pi)$. The residues at $ w\geq5$ begin at order $m^{-1}$ after this substitution. Combining the two terms with the exact scaling of \Eq{4.17} gives
\eq{mass:an}{
 \zeta^{\rm an,[2]}={}&m\left[
 Z_1^{\rm reg}(-1/2;1,1,\alpha)+A+\frac1{12}-\frac1{9\pi}\right]
 \nonumber\\
 &-\frac{A}{3\pi}+O(m^{-1}).
}
Both poles are simple, so these terms contain no $m\ln m$. For a check on the order of the remainder, we can keep one more inverse power of $m$. The residue at $w=4$ contributes $A/(3\pi m)$ in addition to the terms in \Eq{mass:an}.
\begin{widetext}
The $1/m$ coefficient includes the crossed poles at $ w=5,6$; their contributions before identifying the masses are
\eq{10.4}{
 &\frac{(1-2m_p)^2}{960m_g^3},\nonumber\\
 &-\frac{-415+336\alpha^4+60\alpha^2[17+14(m_p-6)m_p]
 +30m_p[45+28(m_p-1)m_p]}{75600\pi m_g^4}.
}
\end{widetext}
On setting $m_g=m_p=m$ these give $1/(240m)$ and $-1/(36\pi m)$ to leading order. Thus the coefficient of $1/m$ in $\zeta^{\rm an,[2]}$ is $A/(3\pi)+1/240-1/(36\pi)$. This term is not included in the large-mass subtraction.

\subsection{Combining the analytical and numerical terms}
As $m$ increases, so does the number of angular momenta with $\nu\lesssim m$. An expansion for each fixed $\nu$ can miss their combined contribution. Appendix~\ref{App:mass} derives an expansion which also covers $\nu$ of order $m$ and large radial momenta. For the empty bag and the Coulomb change, respectively, the result is
\eq{mass:empty}{
 \zeta^{\rm num}(m,0)={}&
 \left(\frac4{9\pi}-\frac13\right)(m^3+m^2)
 +m\left(\frac1{15}-\frac{17}{75\pi}\right)\nonumber\\
 &+\frac1{210}+\frac{134}{11025\pi}+o(1),
}
\eq{mass:Cnum}{
 \zeta_C^{\rm num}={}&m\left[\frac{2A}{\pi}
 +2\sum_{\nu=1}^\infty
 \left(\nu-\sqrt{\nu^2-A}-\frac{A}{2\nu}\right)\right]
 \nonumber\\
 &+\frac{2(A+A^2)}{3\pi}+o(1).
}
Both the fixed-channel contribution and the continuum angular contribution in this formula are necessary. Define
\eq{mass:C}{
 C(\alpha)={}&Z_1^{\rm reg}(-1/2;1,1,\alpha)+A+\frac{2A}{\pi}
 \nonumber\\
 &+2\sum_{\nu=1}^\infty
 \left(\nu-\sqrt{\nu^2-A}-\frac{A}{2\nu}\right).
}
We denote by $P$ the sum of all terms that remain as $m$ grows, including the constant. Adding the analytical and numerical parts gives
\eq{mass:P}{
 P(m,\alpha)={}&
 \left(\frac4{9\pi}-\frac13\right)(m^3+m^2)
 \nonumber\\
 &+m\left(\frac3{20}-\frac{76}{225\pi}+C(\alpha)\right)
 \nonumber\\
 &+\frac1{210}+\frac{134}{11025\pi}
 +\frac{A+2A^2}{3\pi},\\\nn
 \zeta^{[2]}(m,\alpha)&=P(m,\alpha)+o(1).
}
Consequently the complete normalization \Eq{g:norm} is implemented by
\eq{mass:ren}{
 \zeta^{\rm an}&=\zeta^{\rm an,[2]}-P(m,\alpha),\\\nn
 \zeta^{\rm ren}&=\zeta^{\rm num}+\zeta^{\rm an}.
}
No further order of the fixed-mass heat-kernel expansion is discarded in extracting the nondecreasing terms. The derivation by uniform matching avoids attempting to sum that expansion outside its fixed-mass regime of validity.

\subsection{Evaluation of the mass-dependent coefficient}
The retained gamma integral in \Eq{mass:C} can be evaluated directly. For $\gamma=\sqrt{\nu^2-A}$ put $\beta_j=A/[(\gamma+j)^2+A]$. The Euler product for the gamma function gives
\eq{mass:product}{
 &\Psi_\nu((1+u^2)^{-1})-\Psi_\nu(0)
 \nonumber\\
 &\qquad=2\sum_{j=0}^\infty
 \ln\left(1-\frac{\beta_j}{1+u^2}\right).
}
Using $\int_0^\infty\ln(1-\beta/(1+u^2))\dd u =\pi(\sqrt{1-\beta}-1)$, we find
\eq{mass:Z1series}{
 &Z_1^{\rm reg}(-1/2;1,1,\alpha)\nonumber\\
 &=\sum_{\nu=1}^\infty\left[
 4\nu\sum_{j=0}^\infty
 \left(\frac{\gamma+j}{\sqrt{(\gamma+j)^2+A}}-1\right)
 +2A+\frac A\nu\right].
}
The bracket must be kept together; the angular sum then converges. For $j\ge1$ the binomial expansion reduces the inner sum to Hurwitz zeta functions, and $j=0$ can be kept exactly. Thus no extrapolation in the cavity radius is needed to evaluate \Eq{mass:C}. For instance $Z_1^{\rm reg}=-0.0546688252$ and $-0.2047312599$ at $\alpha=0.3$ and $0.5$, respectively.

\subsection{Counterterms for the point charge}
Restoring dimensions, with $m=MR$, the additional energy counterterm in going from the intermediate to the complete normalization is $\Delta E=P/(2R)$, since the energy carries the factor $-1/(2R)$. The empty bag has
\eq{mass:bagct}{
 \Delta E_{\rm bag}=\frac{P(m,0)}{2R}.
}
These are volume, area, curvature and higher-curvature scalings for a sphere. The Coulomb part is
\eq{mass:pointct}{
 \Delta E_C=\frac M2 C(\alpha)+\frac{A+2A^2}{6\pi R}.
}
Its interpretation requires the distinction made in Section~\ref{T25}. The exterior finite parts are $\FP I_4=-4\pi A^2/R$, $\FP {I_{\nabla}}=-4\pi A/R$, and $\Sigma_2=4\pi A$. With $K=2/R$ the additional gauge-restoring contribution from \Eq{g:artifact} is
\eq{mass:rest}{
 \Delta E_{\rm rest}=\frac{MA}{\pi}
 +\frac{A+A^2}{3\pi R}.
}
The bulk quadratic-mass term has already been removed by \Eq{5.17}. The remaining terms in \Eq{mass:pointct} are the Maxwell finite part $\FP {I_{\nabla}}/(24\pi^2)=-A/(6\pi R)$ and
\eq{mass:source}{
 \Delta E_{\rm source}=\frac M2
 \left(C(\alpha)-\frac{2A}{\pi}\right).
}
The latter fixes the zero of the rest energy of the prescribed source, not the mass of a dynamical particle of the Dirac field. Its dependence on the total charge is gauge invariant. In contrast, the spectral-artifact subtractions are not individually gauge invariant; their role is to remove gauge-dependent local terms. The matching with smooth-background counterterms is made in the exterior and does not establish a renormalized smooth-source limit at the origin.

\section{\label{Tresults}Numerical results and infinite space}
\begin{figure}[tbp]
 \includegraphics[width=\columnwidth]{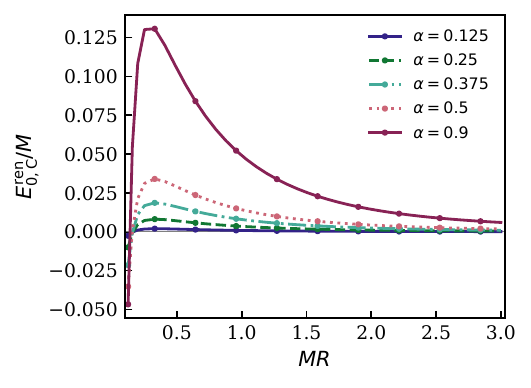}
 \caption{Coulomb-induced normalized vacuum energy in units of $M$,
 versus $MR$. The complete subtraction is applied to the archived
 finite-mass spectral grid (39 radii for each coupling).}
 \label{fig:radius}
\end{figure}

To isolate the effect of the charge we compare two cavities of the same radius, one with the source and one without it. Both energies have already been normalized. Their difference is
\eq{res:EC}{
 E_C^{\rm ren}(R,\alpha)
 =-\frac{\zeta^{\rm ren}(m,\alpha)-\zeta^{\rm ren}(m,0)}{2R}.
}
For comparison $E_C^{[2]}$ denotes the result with only the orders $n\le2$ subtracted. At fixed physical mass the two are related by
\eq{res:relation}{
 E_C^{\rm ren}=E_C^{[2]}
 +\frac M2 C(\alpha)+\frac{A+2A^2}{6\pi R}.
}
Figure~\ref{fig:radius} gives the Coulomb-induced energy as a function of radius. The values use the previously evaluated finite-mass spectral remainder and the complete analytical correction \Eq{res:relation}. A possible classical bag pressure contributes $4\pi B R^3/3$ to the \emph{total} energy (with bag constant $B$); it is not part of the Coulomb-induced quantum energy.

The small-radius limit is different from the question of finiteness at each nonzero radius. At fixed $M>0$ the limit $R\to0$ is the massless limit $m=MR\to0$ of the dimensionless spectral problem. The latter has no zero mode for $0<|\alpha|<1$: the regular solution at zero energy and zero mass has $F/G=(\gamma+\kappa)/\alpha$, and $G+F=0$ would require $\alpha=-\kappa$. The free massless bag likewise has no zero mode. The un-subtracted dimensionless spectral finite part remains regular in this limit: on the diagonal $Z_1$ is proportional to $m$ by \Eq{4.14} and \Eq{4.17}; the derivatives of the coefficient functions in \Eq{4.22} are $O(z)$ at the lower endpoint, and the numerical remainder in \Eq{6.6} has an integrable massless limit. Thus the leading small-$m$ logarithm in the subtracted energy comes from \Eq{5.17}. Together with \Eq{res:relation} this yields
\eq{res:smallR}{
 E_C^{\rm ren}(R,\alpha)=\frac{\alpha^2}{3\pi R}\ln(MR)
 +O(R^{-1}),\qquad R\to0.
}
In particular the complete large-mass subtraction does not make the energy finite at $R=0$; for fixed nonzero $\alpha$ it tends to minus infinity. Figure~\ref{fig:radius} covers only nonzero radii.

\begin{figure}[tbp]
 \includegraphics[width=\columnwidth]{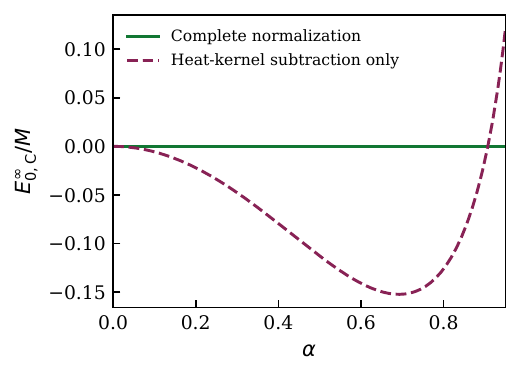}
 \caption{Infinite-radius Coulomb-induced energy in units of $M$.
 The subtraction through $n=2$ gives $-C(\alpha)/2$
 from \Eq{mass:Z1series} and \Eq{mass:C}; the complete
 large-mass normalization gives zero.}
 \label{fig:infinity}
\end{figure}

At the opposite extreme, increasing $R$ at fixed $M$ makes $m=MR$ large. In \Eq{mass:P} the empty-bag terms cancel in the difference. Of the remaining terms, only $mC(\alpha)$ survives division by $2R$ in the limit. Using \Eq{res:relation} we find
\eq{res:limits}{
 \lim_{R\to\infty}E_C^{[2]}(R,\alpha)
 &=-\frac M2 C(\alpha),\\\nn
 \lim_{R\to\infty}E_C^{\rm ren}(R,\alpha)&=0.
}
The first of these is a finite and in general nonzero vacuum energy in infinite space. Figure~\ref{fig:infinity} displays this finite curve together with the value following from the complete normalization. In the latter the zero is analytical, not a fit to the finite-radius data.

This comparison answers the question raised in the Introduction. The existence of a finite result does not by itself establish an unambiguous genuine quantum contribution to the self-energy of a structureless charge. With only $M$ and the dimensionless coupling left in the infinite-space problem, a contribution proportional to $M$ can be shifted by source rest-energy normalization. In particular it cannot survive the complete large-mass prescription without another scale. This does not imply the absence of local vacuum polarization, or that the finite-radius dependence is zero. The radius-independent source term does not contribute to a derivative of the energy with respect to $R$; other radius-dependent local counterterms must of course be matched to the chosen classical system. A finite-size source introduces a second physical scale and provides a distinct problem.

\section{Conclusions}
The calculation separates two questions about the vacuum energy of a point charge. Subtracting the heat-kernel terms through $n=2$ already gives a finite result in infinite space. To decide whether this result is the self-energy of the source we must also specify the finite normalization.

For a Dirac field the mass enters both the spectral weight and the boundary problem. Consequently, even ultraviolet-finite terms can survive when the mass increases. We determined these terms for the whole cavity before taking the difference between the charged and empty bags. For the charge we also had to include the logarithmic term in the heat trace. The normalized total vacuum charge vanishes for every finite $R$ as long as no level crosses zero. This statement allows a nonzero local induced charge density.

For the regular point source the Coulomb-induced vacuum energy is a finite function of the bag radius $R>0$ on the no-crossing branch, as illustrated in Fig.~\ref{fig:radius}. At fixed $M$ and nonzero subcritical $\alpha$ it diverges for $R\to0$ according to \Eq{res:smallR}, whereas the complete normalization gives zero for $R\to\infty$.

An important observation is that the point-Coulomb energy can have a finite infinite-space limit even in a scheme in which the source is assumed to be infinitely heavy and no mass-renormalization condition is imposed on it. The intermediate finite value is removed by complete large-mass normalization. This distinguishes the question of finiteness from that of a genuine quantum self-energy. The finite-source problem, where the source structure introduces additional length scales and where the point limit need not commute with the normalization, is a natural continuation of the present work.

\begin{acknowledgments}
M. B. expresses his sincere gratitude to V. M. Shabaev for many stimulating and fruitful discussions on the subject.
\end{acknowledgments}

\appendix
\renewcommand{\thesection}{\Alph{section}}
\section{\label{TA}Temme quantities entering \texorpdfstring{$\mathcal L_2$}{L2}}
For an arbitrary triple $(a,b,x)$ put
\eq{A.1}{
 a_T&=\frac ax,\qquad b_T=\frac bx,\\\nn
 \lambda&=b-a,\qquad \mu_T=\frac{b-a}{x},
 \nn\\
 \tau_T&=\frac2{b_T+1+\sqrt{(b_T+1)^2-4\mu_T}}.
}
The subscript $T$ marks Temme's variables; $\tau_T$ is distinct from the heat time. Continue the square root and logarithms from positive real parameters along the branch used for the regular Coulomb solution. The saddle-point quantities are
\eq{A.2}{
 t_0&=\mu_T\tau_T,\nonumber\\
 A_T&=\mu_T(\tau_T-\ln\tau_T-1)-a_T\ln(1-\mu_T\tau_T),\nonumber\\
 f_0&=\left(b_T\mu_T\tau_T^2-2\mu_T\tau_T+1\right)^{-1/2}.
}
Writing $\widetilde f_j$ for the normalized Temme coefficients, the logarithmic correction through third order is
\eq{A.3}{
 U=\frac{\widetilde f_1}{x}
 +\frac{\widetilde f_2-\widetilde f_1^2/2}{x^2}
 +\frac{\widetilde f_3-\widetilde f_1\widetilde f_2
                          +\widetilde f_1^3/3}{x^3}.
}
The normalized coefficients are given by the recurrence of Temme and Veling \cite{temm22-33-1221}. The complete coefficients after forming the real Dirac combination and expanding at fixed $z$ are printed in Appendix~\ref{TB}; those are sufficient to evaluate every continued expression in this text. Define the combined saddle and correction function
\eq{A.4}{\mathcal D(a,b,x)=-xA_T(a,b,x)+\ln f_0(a,b,x)+U(a,b,x).}
Then the boundary combination used in \Eq{4.2} is
\eq{A.5}{
 q_{\mathrm{sig}}&=\frac{m_p+i\,\mathrm{sig}\,\nu
                   \sqrt{\xi^2-m_p^2}/\gamma}{2\gamma+1},\nonumber\\
 Q_{\mathrm{sig}}&=q_{\mathrm{sig}}\frac{b(b+1)}{ax}
 \exp\left[\mathcal D(a+1,b+2,x)-\mathcal D(a,b,x)\right].
}
In the shifted function both $a$ and $b$ must be changed, by $1$ and $2$ respectively. In particular, Temme's $A_T$ appears both directly in \Eq{4.2} and inside this shifted difference.

\section{\label{TB}Uniform coefficients}
The coefficient functions below belong to $\mathcal L_2$ as defined in \Eq{4.2}; its elementary subtraction is already included. Put
\eq{B.1}{
 &t=\frac1{\sqrt{1+z^2}},\qquad
 \ell(t)=\ln\frac{1+t}{t},\\\nn
 &
 \mathcal L_{2,\nu}(\nu z)
 =\sum_{k=-1}^{3}\nu^{-k}\sum_{p=0,2,4}\alpha^p h_{p,k}(z;m_p).
}
All coefficients not displayed below vanish. The $p=0$ terms refer to the free Dirac field in a spherical MIT bag; its Bessel uniform expansion was studied in \cite{eliz98-31-1743}. The $p>0$ terms are the Coulomb corrections.
\eq{B.2}{
 h_{0,-1}&=4(t^{-1}-\ell),\nonumber\\
 h_{0,1}&=-\frac16+2m_p t+\frac{t^3}{6},\nonumber\\
 h_{2,1}&=2(-t+\ell),\nonumber\\
 h_{0,2}&=(1/4-m_p)t^4-\frac{t^6}{4}-m_p^2t^2.
}
\eq{B.3}{
 h_{0,3}={}&\frac7{720}
 +(2/5-5m_p/4+m_p^2)t^5
 \\\nn
 &+(-33/32+7m_p/4)t^7+\frac{179t^9}{288}+\frac{2m_p^3t^3}{3},\nonumber\\
 h_{2,3}={}&\frac14-2m_p t^3
 +(3m_p-3/2)t^5+\frac{5t^7}{4}
 \\\nn
 &-\frac{2m_p^2t^2}{1+t},\nonumber\\
 h_{4,3}={}&\frac12\left(-t-\frac{t^3}{3}-t^5+\ell\right).
}
These are equivalent to the forms in terms of $\eta(z)=t^{-1}+\ln[zt/(1+t)]$, since $\eta(z)-\ln z=t^{-1}-\ell(t)$. Every $\partial_z h_{p,k}$ is $O(z)$ at the origin. For the transforms, $\ell(t)=\ln[(1+t)/(2t)]+\ln2$; the constant has zero derivative. This gives precisely the building blocks in Appendix~\ref{TC}.

\section{\label{TC}Mellin transforms}
In this appendix we display the results of the Mellin integrals defined in \Eq{4.23}. All the derivatives have the common initial strip $-1<\Re w<0$. The formulas below give their meromorphic continuations. For a test function $f$ write $\mathfrak M[f]=\Gamma(( w+1)/2)^{-1} \int_0^\infty z^{ w-1}f'(z)\,dz$. Use the following elementary Mellin transforms,
\eq{C.1}{
 \mathcal Q_n( w)&=\mathfrak M[t^n]( w)
 =-\frac n2\frac{\Gamma((n+1- w)/2)}{\Gamma((n+2)/2)},\nonumber\\
 \mathcal L( w)&=\mathfrak M[\ln((1+t)/(2t))]( w)
 =\frac{\Gamma(1- w/2)}{(1- w)\sqrt\pi},\nonumber\\
 \mathcal R( w)&=\mathfrak M[t^2/(1+t)]( w)
 =-\frac{2\Gamma(2- w/2)}{(3- w)\sqrt\pi}.
}
With these we obtain
\eq{C.2}{
 M_{0,-1}&=4(\mathcal Q_{-1}-\mathcal L),\nonumber\\
 M_{0,1}&=2m_p\mathcal Q_1+\frac16\mathcal Q_3,\nonumber\\
 M_{2,1}&=2(-\mathcal Q_1+\mathcal L),\nonumber\\
 M_{0,2}&=(1/4-m_p)\mathcal Q_4-\frac14\mathcal Q_6\\\nn
 &\quad-m_p^2\mathcal Q_2,\nonumber\\
 M_{0,3}&=(2/5-5m_p/4+m_p^2)\mathcal Q_5\nonumber\\
 &+(-33/32+7m_p/4)\mathcal Q_7\nonumber\\
 &\hspace{8mm}+\frac{179}{288}\mathcal Q_9+\frac{2m_p^3}{3}\mathcal Q_3,\nonumber\\
 M_{2,3}&=-2m_p\mathcal Q_3+(3m_p-3/2)\mathcal Q_5\\\nn
 &
 +\frac54\mathcal Q_7-2m_p^2\mathcal R,\nonumber\\
 M_{4,3}&=-\frac12\mathcal Q_1-\frac16\mathcal Q_3
 -\frac12\mathcal Q_5+\frac12\mathcal L.
}

All building blocks on the right of \Eq{C.2} have argument $ w$. The first formula in \Eq{C.1} includes $n=-1$. Some poles of the individual terms cancel in the combinations \(M_{p,k}\).

\paragraph{Insertion into the zeta function.}
The table gives only the normalized radial transforms $M_{p,k}$. The full Mellin kernel in \Eq{4.29} is obtained by multiplying each entry by
\eq{C.3}{
 \frac1{\Gamma(s)}
 \Gamma\!\left(s+\frac{ w-1}{2}\right)
 \zeta_{\rm R}(k- w)m_g^{1-2s- w}.
}
The gamma factor and mass power come from the radial beta integral \Eq{4.25}; the Riemann zeta function comes from the angular sum. Before that sum the last factor is instead $m_g^{1-2s- w}\nu^{ w-k}$, as in the single-channel contribution.

After radial integration the contour is moved once from the common transform strip to $-3<c_A<-2$, where the angular sum converges. This line is retained while $s$ is continued to $-1/2$; the crossed gamma poles $n=0,1,2$ contribute as in \Eq{4.31}.

\onecolumngrid
\section{\label{TD}Explicit regular part and nondecreasing residues of
\texorpdfstring{$Z_2$}{Z2}}
The polynomial part of the regular coefficient is given in \Eq{4.36}. The $n=2$ residue gives
\eq{D.1}{
 r_4={}&\frac49-\frac{\gamma_{\rm E}+\ln2}{3}
 +\zeta_{\rm R}(3)\left(m_p+\frac13-\frac{4\alpha^2}{3}\right)\nonumber-\pi\zeta_{\rm R}(4)
 \left(\frac{45}{256}+\frac{15m_p}{16}+\frac{3m_p^2}{8}\right)\nonumber\\
 &+\zeta_{\rm R}(5)\left[
 \frac{43}{63}+\frac{31m_p}{5}+4m_p^2+\frac{4m_p^3}{3}
 +\alpha^2\left(2+8m_p-\frac{4m_p^2}{5}\right)
 -\frac{8\alpha^4}{3}\right].
}
The $n=1$ and $n=0$ residues give, respectively,
\eq{D.2}{
 r_2={}&\frac56-\frac{\gamma_{\rm E}}3-\frac23\ln2
 +4\zeta_{\rm R}'(-1)+m_p(2-2\gamma_{\rm E}-2\ln2)\nonumber\\
 &+\pi^3\left(\frac1{128}+\frac{m_p}{8}+\frac{m_p^2}{12}\right)
 +\alpha^2(-6+4\gamma_{\rm E}+4\ln2)\nonumber\\
 &+\zeta_{\rm R}(3)\left[-\frac5{126}-\frac{34m_p}{15}
 -\frac{8m_p^2}{3}-\frac{4m_p^3}{3}
 +\frac{4\alpha^2}{3}(m_p^2-3m_p)+\frac{8\alpha^4}{3}\right],
}
\eq{D.3}{
 r_0={}&-\frac{631}{7560}+\frac{\gamma_{\rm E}}{630}
 -\frac{2\ln2}{63}-\frac\pi{64}-4\zeta_{\rm R}'(-3)\nonumber\\
 &+m_p\left[\frac7{10}+\frac{\gamma_{\rm E}}5
 -\frac{2\ln2}{15}+4\zeta_{\rm R}'(-1)+\frac\pi4\right]\nonumber\\
 &+m_p^2\left[-\frac23+\frac43(\gamma_{\rm E}+\ln2)+\frac\pi2\right]
 +\frac{4m_p^3}{3}(-1+\gamma_{\rm E}+\ln2)\nonumber\\
 &+\alpha^2\left[\frac13-\frac23(\gamma_{\rm E}+\ln2)
 +2m_p+4m_p^2(2-\gamma_{\rm E}-\ln2)\right]+\frac{2\alpha^4}{3}.
}
The symbol $\gamma_{\rm E}$ denotes Euler's constant, whereas $\gamma=\sqrt{\nu^2-\alpha^2}$ is unchanged. These are Laurent coefficients of the dimensionless zeta contribution.

For the direct subtraction in \Eq{4.39}, write
\eq{D.4}{
 T_v:=\frac1{2\sqrt\pi}\operatorname*{Res}_{ w=v}
 \left[\Gamma\left(\frac w2-1\right)
 \sum_{p,k}\alpha^p M_{p,k}( w)
 \zeta_{\rm R}(k- w)m_g^{2- w}\right].
}
Evaluation gives
\eq{D.5}{
 T_{-2}&=\frac{m_g^4}{3\pi}\left(\ln\frac{m_g}{2}+\frac14\right)
             -\frac{m_g^4}{\pi}r_4,\nonumber\\
 T_0&=\frac{2m_g^2}{\pi}\left(m_p+\frac13-2\alpha^2\right)
             \left(\ln\frac{m_g}{2}+\frac12\right)
             -\frac{m_g^2}{\pi}r_2,\nonumber\\
 T_1&=m_g\left(m_p^2+m_p-\alpha^2+\frac{\pi^2\alpha^4}{12}\right),
             \nonumber\\
 T_2&=\frac{2D(m_p,\alpha)}\pi\left(\ln\frac{m_g}{2}+1\right)
             -\frac{r_0}{\pi}.
}
Adding these four terms to $Z_2^{\rm reg,an}$ cancels its polynomial and yields \Eq{4.40}. In particular, the quartic logarithm comes from the double Mellin pole at $ w=-2$; this is not a double pole in the zeta variable $s$.

\section{\label{TE}Calculation of the charge coefficients}
Our aim is to obtain the phase in \Eq{3.8}. Forming the product over the two parities first lets us work with a single ratio of Kummer functions. Take $a=\gamma-i\chi$, $b=2\gamma$, $x=2\xi$, $\omega=\sqrt{\xi^2-m^2}$, and define a ratio of Kummer functions (not a new characteristic function) by
\eq{E.1}{
 T=\frac{M(a+1,b+2,2\xi)}{(2\gamma+1)M(a,b,2\xi)}.
}
The product over the angular signs at fixed energy branch is exactly
\eq{E.2}{
 \Phi_{+,\nu}(i\xi)
 =e^{-2\xi}M(a,b,2\xi)^2
     \left[(1+mT)^2+
                  \frac{\nu^2\omega^2}{\gamma^2}T^2\right].
}
The characteristic function in the numerator of the charge ratio is its conjugate. Therefore the required logarithmic difference is
\eq{E.3}{
 \ln\frac{\Phi_{-,\nu}(i\xi)}{\Phi_{+,\nu}(i\xi)}
 =-2i\Ima\left\{2\ln M(a,b,2\xi)
       +\ln\left[(1+mT)^2+
                     \frac{\nu^2\omega^2}{\gamma^2}T^2\right]\right\}.
}
Thus the intermediate product in \Eq{E.2} is over $\sigma$, whereas the final ratio is between $\ep=-1$ and $\ep=+1$.

For a convenient derivation set $u=\xi/\gamma$ and, temporarily treating $\chi$ as an independent fixed parameter, write
\eq{E.4}{
 W(u)=\ln\left[e^{-\gamma u}
                   M(\gamma-i\chi,2\gamma,2\gamma u)\right].
}
Kummer's equation gives
\eq{E.5}{
 W''+(W')^2+\frac{2\gamma}{u}W'
                 -\gamma^2+\frac{2i\gamma\chi}{u}=0.
}
Primes in this appendix denote derivatives at fixed $\chi$. The regular solution has $W(0)=0$; equivalently, its branch can be fixed by the Euler integral for $M$. Put $d=\sqrt{1+u^2}/u$ and expand
\eq{E.6}{
 W'&=\gamma r_{-1}+r_0+\frac{r_1}{\gamma}
                   +\frac{r_2}{\gamma^2}+\frac{r_3}{\gamma^3}+\cdots,\\ \nn
 r_{-1}&=\frac{\sqrt{1+u^2}-1}{u},
 &r_0&=-\frac{r_{-1}'+2i\chi/u}{2d},\\ \nn
 r_n&=-\frac1{2d}\left[r_{n-1}'
                +\sum_{j=0}^{n-1}r_jr_{n-1-j}\right],
 &n&\geq1.
}
The shifted-function identity following from Kummer's recurrence relations gives
\eq{E.7}{
 T&=\frac{W'+i\chi}{u(\gamma^2+\chi^2)},\\ \nn
 (1+mT)^2+\frac{\nu^2\omega^2}{\gamma^2}T^2
 &=\frac{\gamma^2+\chi^2+(W'+i\chi)^2
                         +(2m/u)(W'+i\chi)}{\gamma^2+\chi^2}.
}
In the second identity the physical relation $\chi=\alpha\omega/\xi$ is restored; in particular, $m^2+\nu^2\omega^2/\gamma^2=u^2(\gamma^2+\chi^2)$.

With $\tau=(1+u^2)^{-1/2}$, integration of the imaginary Riccati coefficients and addition of the bag logarithm yield
\eq{E.8}{
 \left[\ln\frac{\Phi_{-,\nu}}{\Phi_{+,\nu}}\right]^{\rm as}(\xi)
 ={}&4i\chi\operatorname{arsinh}u\\ \nn
 &-\frac{2i\chi u\tau}{\gamma^2}
       \left[m\tau^2+(1-\tau^2)
          \left(\frac{\chi^2}{3}-\frac16-\frac{\tau^2}{4}\right)\right]\\ \nn
 &+\frac{2i\chi u\tau^4}{\gamma^3}
       \left[m-\frac{1-\tau^2}{2}\right]
       \left[m+\frac32\tau^2\right]+O(\gamma^{-4}).
}
There is no $\gamma^{-1}$ contribution. Re-expanding $\gamma=\nu-\alpha^2/(2\nu)+O(\nu^{-3})$ and $u=z[1+\alpha^2/(2\nu^2)+O(\nu^{-4})]$, while retaining $\chi$ exactly, gives \Eq{3.8}.

As a numerical check, compare \Eq{3.8} with the exact Kummer expression \Eq{E.3}, for $\alpha=0.6$, $m=0.7$ and $z=1$. The error in $\frac1i\ln(\Phi_{-,\nu}/\Phi_{+,\nu})$ is
\begin{center}
\begin{tabular}{r|r|r}
 $\nu$ & exact minus asymptotic & $\nu^4$ times the error\\ \hline
 10 & $-6.29817\,10^{-6}$ & $-0.0629817$\\
 20 & $-4.06819\,10^{-7}$ & $-0.0650910$\\
 40 & $-2.58274\,10^{-8}$ & $-0.0661181$\\
 80 & $-1.62662\,10^{-9}$ & $-0.0666264$
\end{tabular}
\end{center}
The same fourth-order scaling was checked at $z=0.3$ and $z=3$. This checks the coefficients at fixed $z$; it is not a uniform remainder bound over the complete radial integral.

\section{\label{App:uniform}Independent recurrence and higher angular orders}
Here we check the angular expansion directly from the differential equation. Taking a logarithmic derivative removes the overall normalization of the Kummer solution. We use $R=1$, $z=\xi/\nu$, $t=(1+z^2)^{-1/2}$, $\gamma=(\nu^2-\alpha^2)^{1/2}$, $c=a-\gamma$ and $b=2\gamma$. In intermediate steps $c$ is held independent of $\xi$:
\eq{ext:1.1}{
 F(\xi)&=e^{-\xi}M(\gamma+c,2\gamma,2\xi),\qquad S=F'/F,\nonumber\\
 S'+S^2+\frac{2\gamma}{\xi}S&=1+\frac{2c}{\xi},\qquad F(0)=1.
}
Set $e=1/\nu$, $\rho=(1-\alpha^2e^2)^{1/2}$ and expand $S=\sum_{j\ge0}e^j S_j(z)$ at fixed $c$. With $\rho=\sum_j e^j\rho_j$,
\eq{ext:1.2}{
 S_0&=\frac{\sqrt{1+z^2}-1}{z},\nonumber\\
 S_j&=\frac{2c\,\delta_{j1}/z-\partial_z S_{j-1}
 -\sum_{l=1}^{j-1}S_l S_{j-l}
 -(2/z)\sum_{l=1}^{j}\rho_l S_{j-l}}
 {2(S_0+1/z)},\quad j\ge1.
}
The boundary ratio follows from the Kummer differential equation:
\eq{ext:1.3}{
 H&=\frac{\gamma(\gamma S-c)}{\xi(\gamma^2-c^2)},\nonumber\\
 P&=(1+m_pH)^2+\frac{\nu^2(\xi^2-m_p^2)}{\gamma^2}H^2,\nonumber\\
 \ln\Phi_\nu&=4\,\mathrm{Re}\ln F+2\,\mathrm{Re}\ln P.
}
In the result of the integration $\ln F=\nu\int_0^z S(v)\,dv$ and in the boundary term we then put $c=-i\alpha\sqrt{1-m_p^2/\xi^2}$. The even powers of $c$ are retained upon taking the real part. This gives $\ln\Phi_\nu\sim\sum_{k=-1}^{5}\nu^{-k}H_k(t)$. All terms through $k=3$ reproduce the derivatives of Appendix~\ref{TB} identically.

\subsection{The Coulomb-dependent terms}
Write $\Delta_\alpha H_k=H_k(\alpha)-H_k(0)$. Below we omit $t$-independent terms, which disappear under radial differentiation. For order four,
\eq{ext:2.1}{
 \Delta_\alpha H_4={}&\alpha^2\bigg[
 -m_p^2 t^4(4t^2-3)-m_p t^4(12t^4-14t^2+3)-\frac34 t^6(t^2-1)(8t^2-7)\bigg].
}
For order five introduce $\Delta_\alpha H_5=\alpha^2 p_2+\alpha^4 p_4+\alpha^6 p_6$:
\eq{ext:2.2}{
 p_2={}&m_p^3 t^5(5t^2-1)
 +m_p^2\left(\frac{35}{2}t^9-\frac{75}{4}t^7
 +\frac72t^5-\frac{t^3}{3}-\frac{t^2}{3(1+t)}\right)\nonumber\\
 &+\frac{m_p t^5}{8}(441t^6-763t^4+372t^2-44)\nonumber\\
 &+\frac{5907t^{13}-14829t^{11}+12028t^9-3096t^7}{192},\nonumber\\[2pt]
 p_4={}&-m_p^2\left(t^5+\frac{t^3}{3}+\frac{t^2}{3(1+t)}\right)
 +\frac{m_p t^5}{4}(35t^4-40t^2+8)\nonumber\\
 &+\frac{5}{48}(63t^{11}-112t^9+48t^7),\nonumber\\[2pt]
 p_6={}&\frac14\ln\frac{1+t}{t}
 -\frac{t}{4}-\frac{t^3}{12}-\frac{t^5}{20}
 +\frac{t^7}{4}-\frac{7t^9}{12}.
}
The pure bag coefficients and integration constants can be generated by the same recurrence.

\subsection{Relation to the split representation}
For the retained term $\mathcal L_1$ of \Eq{4.6}, expanding at fixed $z$ and $m_p$ and dropping radial constants gives
\eq{ext:3.1}{
 [\mathcal L_1]_{\nu^{-5}}=
 \frac{\alpha^6}{4}\ln z
 -\frac{(\alpha^4+\alpha^2)m_p^2}{3 z^2}.
}
Its fourth-order coefficient is zero. Consequently, if the original split is retained, the fourth-order $\mathcal L_2$ coefficient is $H_4$ and the fifth-order one is
\eq{ext:3.2}{
 H_5^{(2)}=H_5-\frac{\alpha^6}{4}\ln z
 +\frac{(\alpha^4+\alpha^2)m_p^2}{3z^2}.
}
In a direct extension of \Eq{4.2}, the extra term $C_\nu$ in \Eq{4.3} must also be subtracted once it enters the retained order. Alternatively one may revise the split so that both terms in \Eq{ext:3.1} are moved from $\mathcal L_1$ into the expanded contribution. These are formal fixed-$z$ statements: a new subtraction must be tested at the radial endpoints, especially $z\to0$, before using it under the sum and integral.

As a check, the direct fixed-$z$ expansion at $z=3/2$, $\alpha=0.3$, $m_p=1$, $\nu=80$ has absolute error $1.359\,10^{-9}$ through order three and $3.161\,10^{-14}$ through order five (80-digit evaluation of the exact determinant). The third-order subtraction in this paper suffices when combined with the uniform large-mass estimate below.
\section{\label{App:mass}Uniform large-mass expansion}
We need an estimate which remains valid as the radial variable, the angular momentum, or both become large. The combination $r_\gamma$ introduced below measures their common scale.
\subsection{Uniform Riccati estimate}
Throughout this appendix $A=\alpha^2$, and the coupling lies in a fixed compact subcritical interval. Let $\gamma=\sqrt{\nu^2-A}$, $c=-i\alpha\omega/\xi$, $\xi=\sqrt{m^2+\omega^2}$, $F=e^{-\xi}M(\gamma+c,2\gamma,2\xi)$. Hold $c$ fixed during radial differentiation or integration. Set $S=F'/F$, $r_\gamma=(\gamma^2+\xi^2)^{1/2}$, $\theta=\gamma/r_\gamma$, $v_\gamma=\xi/r_\gamma$. Then
\eq{massapp:1}{
S'+S^2+\frac{2\gamma}{\xi}S&=1+\frac{2c}{\xi},\\
 S_0&=\frac{\xi}{r_\gamma+\gamma},&
 S_j&=-\frac{\xi}{2r_\gamma}
 \left(S'_{j-1}+\sum_{l=1}^{j-1}S_l S_{j-l}
                -\frac{2c}{\xi}\delta_{j1}\right).
}
$S_j=r_\gamma^{-j}$ times a smooth bounded function of $(\theta,v_\gamma,c)$ on the first quadrant of the unit circle. This follows inductively since the derivative of each such coefficient introduces one more power of $r_\gamma^{-1}$; the only exceptional $1/\xi$ cancels in $S_1$. The rational functions have denominators consisting of powers of $1+\theta$, which do not vanish. The approximation $S^{[4]}=\sum_{j=0}^4 S_j$ has Riccati residual $O(r_\gamma^{-5})$.

To bound the error uniformly, write $S=P+iQ$ for imaginary $c$. From $F(0)=1$, $S(0)=c/\gamma$, the real and imaginary parts satisfy
\eq{massapp:2}{
P'&=1+Q^2-P^2-2\gamma P/\xi,\\
 Q'&=2\operatorname{Im}c/\xi-2(P+\gamma/\xi)Q.
}
Consequently $P\ge0$, $|Q|\le|c|/\gamma$, and $P\le\sqrt{1+|c|^2/\gamma^2}$. These invariant bounds also give global existence of the regular Riccati solution on $\xi>0$. They are uniform for $|\alpha|\le\alpha_*<1$ and $\nu\ge1$. For $E=S-S^{[4]}$ the exact error equation is
\eq{massapp:3}{
E'+(S+S^{[4]}+2\gamma/\xi)E=-\operatorname{res}(S^{[4]}).
}
For sufficiently large $\xi$, the real part of its damping coefficient is bounded below by a positive constant times $r_\gamma/\xi$: if $\gamma\ge\xi$ use $2\gamma/\xi$; otherwise use $S_0$ and $P\ge0$, with $S_j=O(r_\gamma^{-j})$. Integrating on $[\xi/2,\xi]$ bounds the contribution from its left endpoint exponentially in $r_\gamma$. The integrated residual on this interval is $O(r_\gamma^{-5})$, using the comparability of $r_\gamma$ throughout the interval. Thus
\eq{massapp:4}{
S=S^{[4]}+O(r_\gamma^{-5}),\qquad \xi\ge m,\quad m\to\infty.
}
This is uniform in $\nu$ and in the full radial integration region.

The normalized Kummer logarithm is
\eq{massapp:5}{
K=\ln M(a,b,2\xi)-\ln\frac{\Gamma(b)}{\Gamma(a)}
 +(b-a)\ln(2\xi)-2\xi,
 \qquad K(\infty)=0
}
at fixed $\gamma,c$, where $a=\gamma+c$, $b=2\gamma$. Integrating the Riccati error from $\xi$ to infinity gives an $O(r_\gamma^{-4})$ error for $K$. For example its real part is
\eq{massapp:6}{
\Rea K={}&r_\gamma-\xi+\gamma\ln\frac{\xi}{r_\gamma+\gamma}
 +\frac12\ln(1+\theta)\nonumber\\
 &+\frac{12c^2-5\theta^2+6\theta}{24r_\gamma}
 +\frac{(-8\theta^2+4\theta+8)c^2
       +5\theta^4-5\theta^3-4\theta^2+4\theta}{16r_\gamma^2}
 +\frac{q_3(\theta,c)}{r_\gamma^3}+O(r_\gamma^{-4}),
}
with
\eq{massapp:7}{
q_3(\theta,c)-q_3(\theta,0)=
 \frac{5-3\theta^2}{24}c^4
 +\frac{75\theta^4-48\theta^3-105\theta^2+48\theta+34}{48}c^2.
}
The bag factor is exact in terms of $S$:
\eq{massapp:8}{
H&=\frac{\gamma(\gamma S-c)}{\xi(\gamma^2-c^2)},&
 B&=(1+mH)^2+\frac{\nu^2(\xi^2-m^2)}{\gamma^2}H^2,\\
 \ln\Phi_\nu&=4\Rea\ln F+2\Rea\ln B.
}
Using the approximation to $S$ in $B$ gives at least $O(r_\gamma^{-4})$ error in the logarithm in the large-$m$ region. For large $\nu$ this follows by perturbation of a real positive leading bag factor. The finitely many remaining channels have the nonzero limiting bag factor displayed in the next section. No assumption of a uniform expansion at fixed $\xi/\nu$ is needed.

\subsection{Coulomb-dependent calculation}
Put
\eq{massapp:9}{
e=\nu^{-1},\quad r=(\nu^2+\xi^2)^{1/2},\quad
 t=\nu/r,\quad v=\xi/r,\quad p=m/\xi,\quad b_*=m/r=pv,\quad
 L=\operatorname{arsinh}(\nu/\xi).
}
The symbol $b_*$ is distinct from the Kummer parameter $b$. Let $D=\Delta_\alpha[\mathcal R_{E,\nu}]_0$. Using \Eq{4.2}, \Eq{4.3} and Appendix~\ref{TB} gives exactly
\eq{massapp:10}{
D={}&4\Rea\Delta_\alpha K+2\Rea\Delta_\alpha\ln B
       -\ln(1-Ae^2)-\mathcal T,\\
 \mathcal T={}&2Ae(L-t+p^2t)
 \\\nn
 &+Ae^2\big[p^2+pv t^2(-2+3t^2)\big]\nonumber\\
 &+e^3\left[A(-3t^5/2+5t^7/4)
 +\frac{A^2}{2}(L-t-t^3/3-t^5)\right].
}
In particular the fixed-channel limit is obtained without an expansion in $\alpha$: with $t\to0$, $\xi H\to\gamma/(\gamma+c)$, $B\to2\gamma(1+p)/(\gamma+c)$, so
\eq{massapp:11}{
J_\nu(p)=-\ln(1-Ae^2p^2)-Ae^2p^2.
}
Inserting the uniform Riccati expressions and expanding at fixed $t,p$ in $e$ gives
\eq{massapp:12}{
D={}&J_\nu(p)+e^2 g_2(t,p)+e^3 g_3(t,p)
      +O(e^4 W)+O(r^{-4}),\\
 g_2={}&A t^2 b_*^2
 \frac{3-4t^2+(5-3t^2)b_*+2b_*^2}{(1+b_*)^2}.
}
To display $g_3$, use $s=\sqrt{1+u^2}=1/p$ with $u=\omega/m$. It has the form $g_3=t^3[A P_2(b_*,s)+A^2 P_4(b_*,s)]$, where
\eq{massapp:13}{
P_2(b_*,s)={}&
 b_*^4(-15s^4/2+25s^2/4)+b_*^3(4s^4-4s^2)\nonumber\\
 &+b_*^2(-3s^4/2+15s^2/2-15/4)+b_*(2-3s^2)\nonumber\\
 &-\frac{3s^2(s^2-1)}{2(1+b_*)^2}
 +\frac{(s^2-1)^2}{(1+b_*)^3}
 +\frac{s^4+s^2}{2}-1+\frac1{3s^2},\\
 P_4(b_*,s)={}&\frac{1+s^2}{3s^4}
              +b_*^2\left(\frac1{2s^2}-1\right).
}

Here is the bound needed for the matching and the constant term. For $t\le1/\sqrt2$ the error after extracting the displayed terms has $|W|\le C t^2$. Indeed the uniform approximation is smooth in $t,p$ near $t=0$ (real parts are even in $c$); its value at $t=0$ is $J_\nu$, and its first $t$ derivative is zero for every $p,e$. Specifically the $K_0$ and $c^2/(2r_\gamma)$ linear terms give $2Ae p^2t$, canceled by $\mathcal T$; the linear $2(\gamma/\nu-1)t$ from $2\ln(1+\theta)$ cancels the bag logarithm. This cancellation is exact in $e$ and $p$. Taylor's estimate, after subtracting the second and third orders in $e$, therefore has the additional factor $t^2$. For $t\ge1/\sqrt2$, $|W|\le C(1+L)$: only $K_0$ contains the possibly large logarithm $L$, and all the other terms and their required $e$ derivatives are bounded. The $e$ Taylor estimate is used for $\nu$ above a fixed sufficiently large cutoff; for the finite remaining channels the estimate $O(t^2)$ after subtracting $J_\nu$ suffices.

To see that the error is $o(1)$ in the energy sum, set $a=\nu/m$. We have
\eq{massapp:14}{
\int_0^\infty t^2\dd u=\frac{\pi a^2}{2\sqrt{1+a^2}}.
}
For $\nu\le m$ the fourth-order remainder contributes at most $C m\sum_{\nu\le m}\nu^{-3}(\nu/m)^2=O((1+\ln m)/m)$. For $\nu>m$ it is $O(m^{-1})$ by the large-$a$ bound on this integral and $\int_{s\le a}(1+L)\dd u\le Ca$. Also $m\sum_\nu\nu\int_0^\infty r^{-4}\dd u=O(m^{-1})$. These estimates control the intermediate matching region, the large angular momenta and the radial tail.

Integrating $J_\nu$ gives exactly the fixed-channel term in \Eq{mass:Cnum}. For the second order put $y=\nu/m$, $d=\sqrt{y^2+s^2}$. Then $e^2g_2=AF(y,u)/m^2$ with
\eq{massapp:15}{
F(y,u)=\frac{3d^3+5d^2-4dy^2+2d-3y^2}{d^5(d+1)^2},
}
and $\int y\dd y\dd u\,F=1$. The Riemann sum has no constant correction, since the integrand of the angular Riemann sum vanishes at $y=0$. Its Euler--Maclaurin error is $O(m^{-1})$ after multiplication by $m$ (the first two derivatives are integrable).

The third-order term gives the constant
\eq{massapp:16}{
\frac2\pi\int_0^\infty\dd u\int_0^\infty\frac{\dd y}{y^2}
 g_3(t,p)=\frac{2(A+A^2)}{3\pi}.
}
Indeed, at fixed $u$, $t=y/d$, $b_*=1/d$ and $t^3\dd y/y^2=-\dd b_*$. Direct integration of the displayed polynomials and rational terms yields
\eq{massapp:17}{
\int_0^{1/s}P_2(b_*,s)\dd b_*=\frac1{3s^3},\qquad
 \int_0^{1/s}P_4(b_*,s)\dd b_*=\frac1{2s^5}.
}
Both radial integrals equal $1/3$. The third-order Riemann sum converges: near $y=0$, $g_3=O(t^2)$, whereas at large $y$, the $u$-integrated bound is at most logarithmic squared, divided by $y^2$. This proves the claimed two-term asymptotic formula rather than a numerical fit.

\subsection{Empty bag}
At $\alpha=0$, only the bag logarithm changes with the mass at fixed $\xi,\nu$; the massless remainder is uniformly $O(r^{-4})$. Writing $S_0=v/(1+t)$, the mass difference of the bag logarithm is $2\ln[(1+2pS+S^2)/(1+S^2)]$. Subtracting the mass terms of Appendix~\ref{TB} gives
\eq{massapp:18}{
[\mathcal R_{E,\nu}]_0=f_0+r^{-1}f_1+r^{-2}f_2+r^{-3}f_3+O(r^{-4}),
}
where in this section only write $b=b_*$:
\eq{massapp:19}{
f_0={}&2\ln(1+b)-2b+b^2-2b^3/3,\\
 f_1={}&-\frac{b^3 t^2}{1+b},\\
 f_2={}&-\frac{b^2t^2(7bt^2-5b+8t^2-5)}{4(1+b)^2},\\
 f_3={}&-\frac{bt^2}{24(1+b)^3}
 \big[107b^2t^4-153b^2t^2+48b^2\nonumber\\
 &\hspace{22mm}+231bt^4-321bt^2+96b
                 +126t^4-168t^2+48\big].
}
For the continuum contribution let $I_j=\int y\dd y\dd u\,d^{-j}f_j$. Polar integration in $(y,u)$ gives
\eq{massapp:20}{
I_0=I_1&=\frac29-\frac\pi6,\\\nn
 I_2&=-\frac\pi{120}-\frac1{450},\\\nn
 I_3&=\frac{67}{11025}+\frac\pi{420}.
}
The single nonvanishing Euler--Maclaurin term required here is $-m f'_{{\rm ang},0}(0)/12$ before the factor $2/\pi$, where $f_{{\rm ang},0}(y)=y\int f_0\dd u$. Specifically $f'_{{\rm ang},0}(0)=4/3-\pi/2$; $f'_{{\rm ang},1}(0)=0$ owing to the factor $t^2$. The derivatives needed for Euler--Maclaurin are integrable (the functions are smooth at the origin and decay algebraically). Consequently
\eq{massapp:21}{
\zeta^{\rm num}(m,0)={}&
 \left(\frac4{9\pi}-\frac13\right)(m^3+m^2)
 +m\left(\frac1{15}-\frac{17}{75\pi}\right)\nonumber\\
 &+\frac1{210}+\frac{134}{11025\pi}+o(1).
}
Adding $\zeta^{\rm an,[2]}(m,0)=m(1/12-1/(9\pi))+o(1)$ and the Coulomb part proves \Eq{mass:P}.

As a numerical check on the cubic matching coefficient, at $(y,u,\alpha)=(0.5,0.7,0.3)$ and $m=320$, $\nu^3(D-J_\nu-e^2g_2)=0.000474464872238$, compared with $g_3=0.000477280284424$. The difference decreases as $1/\nu$ over the sequence $m=40,80,160,320$. The integrals for the empty bag were evaluated symbolically.

\twocolumngrid


\begin{thebibliography}{19}%
\makeatletter
\providecommand \@ifxundefined [1]{%
 \@ifx{#1\undefined}
}%
\providecommand \@ifnum [1]{%
 \ifnum #1\expandafter \@firstoftwo
 \else \expandafter \@secondoftwo
 \fi
}%
\providecommand \@ifx [1]{%
 \ifx #1\expandafter \@firstoftwo
 \else \expandafter \@secondoftwo
 \fi
}%
\providecommand \natexlab [1]{#1}%
\providecommand \enquote  [1]{``#1''}%
\providecommand \bibnamefont  [1]{#1}%
\providecommand \bibfnamefont [1]{#1}%
\providecommand \citenamefont [1]{#1}%
\providecommand \href@noop [0]{\@secondoftwo}%
\providecommand \href [0]{\begingroup \@sanitize@url \@href}%
\providecommand \@href[1]{\@@startlink{#1}\@@href}%
\providecommand \@@href[1]{\endgroup#1\@@endlink}%
\providecommand \@sanitize@url [0]{\catcode `\\12\catcode `\$12\catcode
  `\&12\catcode `\#12\catcode `\^12\catcode `\_12\catcode `\%12\relax}%
\providecommand \@@startlink[1]{}%
\providecommand \@@endlink[0]{}%
\providecommand \url  [0]{\begingroup\@sanitize@url \@url }%
\providecommand \@url [1]{\endgroup\@href {#1}{\urlprefix }}%
\providecommand \urlprefix  [0]{URL }%
\providecommand \Eprint [0]{\href }%
\providecommand \doibase [0]{https://doi.org/}%
\providecommand \selectlanguage [0]{\@gobble}%
\providecommand \bibinfo  [0]{\@secondoftwo}%
\providecommand \bibfield  [0]{\@secondoftwo}%
\providecommand \translation [1]{[#1]}%
\providecommand \BibitemOpen [0]{}%
\providecommand \bibitemStop [0]{}%
\providecommand \bibitemNoStop [0]{.\EOS\space}%
\providecommand \EOS [0]{\spacefactor3000\relax}%
\providecommand \BibitemShut  [1]{\csname bibitem#1\endcsname}%
\let\auto@bib@innerbib\@empty
\bibitem [{\citenamefont {Wichmann}\ and\ \citenamefont
  {Kroll}(1956)}]{wich56-101-843}%
  \BibitemOpen
  \bibfield  {author} {\bibinfo {author} {\bibfnamefont {E.~H.}\ \bibnamefont
  {Wichmann}}\ and\ \bibinfo {author} {\bibfnamefont {N.~M.}\ \bibnamefont
  {Kroll}},\ }\href {https://doi.org/10.1103/PhysRev.101.843} {\bibfield
  {journal} {\bibinfo  {journal} {Phys. Rev.}\ }\textbf {\bibinfo {volume}
  {101}},\ \bibinfo {pages} {843} (\bibinfo {year} {1956})}\BibitemShut
  {NoStop}%
\bibitem [{\citenamefont {Greiner}\ \emph {et~al.}(1985)\citenamefont
  {Greiner}, \citenamefont {M\"uller},\ and\ \citenamefont
  {Rafelski}}]{greiner85}%
  \BibitemOpen
  \bibfield  {author} {\bibinfo {author} {\bibfnamefont {W.}~\bibnamefont
  {Greiner}}, \bibinfo {author} {\bibfnamefont {B.}~\bibnamefont {M\"uller}},\
  and\ \bibinfo {author} {\bibfnamefont {J.}~\bibnamefont {Rafelski}},\
  }\href@noop {} {\emph {\bibinfo {title} {{Quantum Electrodynamics of Strong
  Fields}}}}\ (\bibinfo  {publisher} {Springer-Verlag},\ \bibinfo {year}
  {1985})\BibitemShut {NoStop}%
\bibitem [{\citenamefont {Chodos}\ \emph {et~al.}(1974)\citenamefont {Chodos},
  \citenamefont {Jaffe}, \citenamefont {Johnson}, \citenamefont {Thorn},\ and\
  \citenamefont {Weisskopf}}]{chod74-9-3471}%
  \BibitemOpen
  \bibfield  {author} {\bibinfo {author} {\bibfnamefont {A.}~\bibnamefont
  {Chodos}}, \bibinfo {author} {\bibfnamefont {R.}~\bibnamefont {Jaffe}},
  \bibinfo {author} {\bibfnamefont {K.}~\bibnamefont {Johnson}}, \bibinfo
  {author} {\bibfnamefont {C.}~\bibnamefont {Thorn}},\ and\ \bibinfo {author}
  {\bibfnamefont {V.}~\bibnamefont {Weisskopf}},\ }\href@noop {} {\bibfield
  {journal} {\bibinfo  {journal} {Phys.~Rev.~D}\ }\textbf {\bibinfo {volume}
  {9}},\ \bibinfo {pages} {3471} (\bibinfo {year} {1974})}\BibitemShut
  {NoStop}%
\bibitem [{\citenamefont {Milton}(1980)}]{milt80-22-1444}%
  \BibitemOpen
  \bibfield  {author} {\bibinfo {author} {\bibfnamefont {K.}~\bibnamefont
  {Milton}},\ }\href@noop {} {\bibfield  {journal} {\bibinfo  {journal}
  {Phys.~Rev.~D}\ }\textbf {\bibinfo {volume} {22}},\ \bibinfo {pages} {1444}
  (\bibinfo {year} {1980})}\BibitemShut {NoStop}%
\bibitem [{\citenamefont {Milton}(1983)}]{milt83-150-432}%
  \BibitemOpen
  \bibfield  {author} {\bibinfo {author} {\bibfnamefont {K.}~\bibnamefont
  {Milton}},\ }\href@noop {} {\bibfield  {journal} {\bibinfo  {journal} {Ann.
  Phys.}\ }\textbf {\bibinfo {volume} {150}},\ \bibinfo {pages} {432} (\bibinfo
  {year} {1983})}\BibitemShut {NoStop}%
\bibitem [{\citenamefont {Bordag}\ \emph {et~al.}(1997)\citenamefont {Bordag},
  \citenamefont {Elizalde}, \citenamefont {Kirsten},\ and\ \citenamefont
  {Leseduarte}}]{bord97-56-4896}%
  \BibitemOpen
  \bibfield  {author} {\bibinfo {author} {\bibfnamefont {M.}~\bibnamefont
  {Bordag}}, \bibinfo {author} {\bibfnamefont {E.}~\bibnamefont {Elizalde}},
  \bibinfo {author} {\bibfnamefont {K.}~\bibnamefont {Kirsten}},\ and\ \bibinfo
  {author} {\bibfnamefont {S.}~\bibnamefont {Leseduarte}},\ }\href@noop {}
  {\bibfield  {journal} {\bibinfo  {journal} {Phys.~Rev.~D}\ }\textbf {\bibinfo
  {volume} {56}},\ \bibinfo {pages} {4896} (\bibinfo {year} {1997})},\ \Eprint
  {https://arxiv.org/abs/hep-th/9608071} {hep-th/9608071} \BibitemShut
  {NoStop}%
\bibitem [{\citenamefont {Elizalde}\ \emph {et~al.}(1998)\citenamefont
  {Elizalde}, \citenamefont {Bordag},\ and\ \citenamefont
  {Kirsten}}]{eliz98-31-1743}%
  \BibitemOpen
  \bibfield  {author} {\bibinfo {author} {\bibfnamefont {E.}~\bibnamefont
  {Elizalde}}, \bibinfo {author} {\bibfnamefont {M.}~\bibnamefont {Bordag}},\
  and\ \bibinfo {author} {\bibfnamefont {K.}~\bibnamefont {Kirsten}},\
  }\href@noop {} {\bibfield  {journal} {\bibinfo  {journal} {J. Phys. A}\
  }\textbf {\bibinfo {volume} {31}},\ \bibinfo {pages} {1743} (\bibinfo {year}
  {1998})},\ \Eprint {https://arxiv.org/abs/hep-th/9707083} {hep-th/9707083}
  \BibitemShut {NoStop}%
\bibitem [{\citenamefont {Bordag}\ and\ \citenamefont
  {Pirozhenko}(2026)}]{bord26-1}%
  \BibitemOpen
  \bibfield  {author} {\bibinfo {author} {\bibfnamefont {M.}~\bibnamefont
  {Bordag}}\ and\ \bibinfo {author} {\bibfnamefont {I.~G.}\ \bibnamefont
  {Pirozhenko}},\ }\href {https://arxiv.org/abs/2611.12294} {\bibinfo {title}
  {{Zeta function in Coulomb background}}} (\bibinfo {year} {2026}),\ \Eprint {https://arxiv.org/abs/2611.12294}
  {arXiv:2611.12294 [hep-th]} \BibitemShut {NoStop}%
\bibitem [{\citenamefont {Temme}\ and\ \citenamefont
  {Veling}(2022)}]{temm22-33-1221}%
  \BibitemOpen
  \bibfield  {author} {\bibinfo {author} {\bibfnamefont {N.}~\bibnamefont
  {Temme}}\ and\ \bibinfo {author} {\bibfnamefont {E.}~\bibnamefont {Veling}},\
  }\href {https://doi.org/10.1016/j.indag.2022.08.001}
  {\bibfield  {journal} {\bibinfo  {journal} {Indagationes Mathematicae}\
  }\textbf {\bibinfo {volume} {33}},\ \bibinfo {pages} {1221} (\bibinfo {year}
  {2022})}\BibitemShut {NoStop}%
\bibitem [{\citenamefont {Grashin}\ and\ \citenamefont
  {Sveshnikov}(2022)}]{gras22-106-013003}%
  \BibitemOpen
  \bibfield  {author} {\bibinfo {author} {\bibfnamefont {P.}~\bibnamefont
  {Grashin}}\ and\ \bibinfo {author} {\bibfnamefont {K.}~\bibnamefont
  {Sveshnikov}},\ }\bibfield  {journal} {\bibinfo  {journal} {PHYSICAL REVIEW
  D}\ }\textbf {\bibinfo {volume} {106}},\ \href
  {https://doi.org/10.1103/PhysRevD.106.013003} {10.1103/PhysRevD.106.013003}
  (\bibinfo {year} {2022})\BibitemShut {NoStop}%
\bibitem [{\citenamefont {Krasnov}\ and\ \citenamefont
  {Sveshnikov}(2022)}]{kras22-2209-00125}%
  \BibitemOpen
  \bibfield  {author} {\bibinfo {author} {\bibfnamefont {A.}~\bibnamefont
  {Krasnov}}\ and\ \bibinfo {author} {\bibfnamefont {K.}~\bibnamefont
  {Sveshnikov}},\ }\href {https://doi.org/10.48550/arXiv.2209.00125} {\bibinfo
  {title} {Estimating the realistic start-up of spontaneous emission in the
  supercritical {QED}}}
  (\bibinfo {year} {2022}),\ \Eprint {https://arxiv.org/abs/2209.00125}
  {arXiv:2209.00125 [hep-ph]} \BibitemShut {NoStop}%
\bibitem [{Bordag et~al.(2009)}]{BKMM}
{M.~Bordag, G.~L.~Klimchitskaya, U.~Mohideen, and V.~M.~Mostepanenko,
\emph{Advances in the Casimir Effect} (Oxford University Press, Oxford, 2009).}
\bibitem [{\citenamefont {Markus}(1988)}]{markus1988pencil}%
  \BibitemOpen
  \bibfield  {author} {\bibinfo {author} {\bibfnamefont {A.~S.}\ \bibnamefont
  {Markus}},\ }\href@noop {} {\emph {\bibinfo {title} {Introduction to the
  Spectral Theory of Polynomial Operator Pencils}}},\ \bibinfo {series}
  {Translations of Mathematical Monographs}, Vol.~\bibinfo {volume} {71}\
  (\bibinfo  {publisher} {American Mathematical Society},\ \bibinfo {address}
  {Providence, RI},\ \bibinfo {year} {1988})\BibitemShut {NoStop}%
\bibitem [{\citenamefont {Branson}\ and\ \citenamefont
  {Gilkey}(1990)}]{bran90-15-245}%
  \BibitemOpen
  \bibfield  {author} {\bibinfo {author} {\bibfnamefont {T.~P.}\ \bibnamefont
  {Branson}}\ and\ \bibinfo {author} {\bibfnamefont {P.~B.}\ \bibnamefont
  {Gilkey}},\ }\href {https://doi.org/10.1080/03605309008820741} {\bibfield
  {journal} {\bibinfo  {journal} {Communications in Partial Differential
  Equations}\ }\textbf {\bibinfo {volume} {15}},\ \bibinfo {pages} {245}
  (\bibinfo {year} {1990})}\BibitemShut {NoStop}%
\bibitem [{\citenamefont {Branson}\ \emph {et~al.}(1999)\citenamefont
  {Branson}, \citenamefont {Gilkey}, \citenamefont {Kirsten},\ and\
  \citenamefont {Vassilevich}}]{bran99-563-603}%
  \BibitemOpen
  \bibfield  {author} {\bibinfo {author} {\bibfnamefont {T.}~\bibnamefont
  {Branson}}, \bibinfo {author} {\bibfnamefont {P.}~\bibnamefont {Gilkey}},
  \bibinfo {author} {\bibfnamefont {K.}~\bibnamefont {Kirsten}},\ and\ \bibinfo
  {author} {\bibfnamefont {D.}~\bibnamefont {Vassilevich}},\ }\href@noop {}
  {\bibfield  {journal} {\bibinfo  {journal} {Nucl.~Phys.~B}\ }\textbf
  {\bibinfo {volume} {563}},\ \bibinfo {pages} {603} (\bibinfo {year}
  {1999})},\ \Eprint {https://arxiv.org/abs/hep-th/9906144} {hep-th/9906144}
  \BibitemShut {NoStop}%
\bibitem [{\citenamefont {Vassilevich}(2003)}]{vass03-388-279}%
  \BibitemOpen
  \bibfield  {author} {\bibinfo {author} {\bibfnamefont {D.}~\bibnamefont
  {Vassilevich}},\ }\href@noop {} {\bibfield  {journal} {\bibinfo  {journal}
  {Phys. Rept.}\ }\textbf {\bibinfo {volume} {388}},\ \bibinfo {pages} {279}
  (\bibinfo {year} {2003})}\BibitemShut {NoStop}%
\bibitem [{\citenamefont {Kalinichenko}\ and\ \citenamefont
  {Kazinski}(2017)}]{kali17-77-880}%
  \BibitemOpen
  \bibfield  {author} {\bibinfo {author} {\bibfnamefont {I.}~\bibnamefont
  {Kalinichenko}}\ and\ \bibinfo {author} {\bibfnamefont {P.}~\bibnamefont
  {Kazinski}},\ }\href {https://doi.org/10.1140/epjc/s10052-017-5450-0}
  {\bibfield  {journal} {\bibinfo  {journal} {Eur. Phys. J. C}\ }\textbf
  {\bibinfo {volume} {{77}}},\ \bibinfo {pages} {{880}} (\bibinfo {year}
  {{2017}})}\BibitemShut {NoStop}%
\bibitem [{\citenamefont {Kirchberg}\ \emph {et~al.}(2006)\citenamefont
  {Kirchberg}, \citenamefont {Kirsten}, \citenamefont {Santangelo},\ and\
  \citenamefont {Wipf}}]{kirc06-39-9573}%
  \BibitemOpen
  \bibfield  {author} {\bibinfo {author} {\bibfnamefont {A.}~\bibnamefont
  {Kirchberg}}, \bibinfo {author} {\bibfnamefont {K.}~\bibnamefont {Kirsten}},
  \bibinfo {author} {\bibfnamefont {E.~M.}\ \bibnamefont {Santangelo}},\ and\
  \bibinfo {author} {\bibfnamefont {A.}~\bibnamefont {Wipf}},\ }\href
  {https://doi.org/10.1088/0305-4470/39/30/012} {\bibfield  {journal} {\bibinfo
   {journal} {J.~Phys.~A:~Math.~Gen.}\ }\textbf {\bibinfo {volume} {39}},\
  \bibinfo {pages} {9573} (\bibinfo {year} {2006})},\ \Eprint
  {https://arxiv.org/abs/hep-th/0605067} {arXiv:hep-th/0605067 [hep-th]}
  \BibitemShut {NoStop}%
\bibitem [{\citenamefont {Gallone}\ and\ \citenamefont
  {Michelangeli}(2019)}]{gallone2017dirac}%
  \BibitemOpen
  \bibfield  {author} {\bibinfo {author} {\bibfnamefont {M.}~\bibnamefont
  {Gallone}}\ and\ \bibinfo {author} {\bibfnamefont {A.}~\bibnamefont
  {Michelangeli}},\ }\href {https://doi.org/10.1007/s13324-018-0219-7}
  {\bibfield  {journal} {\bibinfo  {journal} {Anal. Math. Phys.}\ }\textbf
  {\bibinfo {volume} {9}},\ \bibinfo {pages} {585} (\bibinfo {year}
  {2019})}\BibitemShut {NoStop}%
\end{thebibliography}
\end{document}